\documentclass[final,5p,times,10pt]{elsarticle}

\usepackage[T1]{fontenc}

\usepackage{amsmath}
\usepackage{newtxtext,newtxmath}   
\usepackage{bm}

\usepackage{graphicx}
\usepackage{xcolor}
\usepackage{siunitx}
\usepackage{booktabs}   
\usepackage{multirow}   
\usepackage{longtable}
\usepackage{subcaption}
\usepackage{float}
\usepackage{xspace}

\usepackage{tikz}
\usetikzlibrary{arrows.meta, backgrounds}
\pgfdeclarelayer{foreground}
\pgfsetlayers{main,foreground}

\usepackage[pdfusetitle = false]{hyperref}
\hypersetup{colorlinks=true, linkcolor=black, citecolor=black, urlcolor=black}
\biboptions{sort&compress}

\newcommand*\chem[1]{\ensuremath{\mathrm{#1}}}
\newcommand{\bhmax}{\ensuremath{(BH)_\mathrm{max}}\xspace}

\newcommand{\ax}{\ensuremath{A_\mathrm{x}}\xspace}

\newcommand{\hc}{\ensuremath{H_\mathrm{C}}\xspace}

\begin{document}
\begin{frontmatter}
\title{Graph Neural Networks for Explainable and Uncertainty-Aware Design of Permanent-Magnet Microstructures}

\author[kr]{H. Moustafa\texorpdfstring{\corref{cor1}}{}}
\ead{heisam.moustafa@donau-uni.ac.at}
\author[wpi,uv]{S. Schaffer}
\author[esi]{C. O. W. Trost}
\author[kr]{A. Kovacs}
\author[wpi,uv]{L. Exl}
\author[kr]{H. Oezelt}
\cortext[cor1]{Corresponding author}

\affiliation[kr]{organization={Department for Integrated Sensor Systems, University for Continuing Education Krems},city={Wr. Neustadt},country={Austria}}
\affiliation[wpi]{organization={Wolfgang Pauli Institute},city={Vienna},country={Austria}}
\affiliation[uv]{organization={Department of Mathematics, University of Vienna},city={Vienna},country={Austria}}
\affiliation[esi]{organization={Erich Schmid Institute of Materials Science, Austrian Academy of Sciences},addressline={Jahnstrasse 12},postcode={8700},city={Leoben},country={Austria}}

\begin{abstract}
The performance of permanent magnets is governed by a complex relationship between microstructure and intrinsic magnetic properties, yet predicting this relationship typically relies on computationally expensive micromagnetic simulations. We develop a graph neural network surrogate for an embedded Stoner--Wohlfarth reduced-order model (ESW). We train it on 1612 synthetic microstructures, represented as grain adjacency graphs. All have the intrinsic material properties of \chem{Nd_2Fe_{14}B} and a non-magnetic intergranular phase that exchange-decouples the grains. Three independently trained models predict coercivity, maximum energy product, and the applied field at which each grain switches. For coercivity, the primary target considered in this work, an $R^2=0.97$ is achieved on the test set within the training distribution. Beyond predictive accuracy, we investigate both physical interpretability and model reliability. Saliency analysis, a gradient-based method to interpret the relation between input and output in a machine learning model, identifies the magnetocrystalline easy-axis orientation as the dominant feature for all prediction targets. Consistent with this finding, the maximum energy product without the non-magnetic phase can be described by a function of the volume-weighted easy-axis orientation alone. By fitting the data, the model indirectly reproduces this physical relation. The maximum energy product of the magnet follows by multiplying with the squared volume fraction of the magnetic grains. Coercivity, by contrast, depends strongly on the microstructure. On larger microstructures outside the training range, the coercivity model still reaches $R^2=0.82$.
Predictive uncertainty is quantified using heteroscedastic variance estimation, Monte Carlo dropout, and deep ensembles. While both approaches give accurate predictions and reasonable uncertainty estimates within the training distribution, in our setup only deep ensembles reliably predict higher epistemic uncertainty for out-of-distribution microstructures. Finally, the surrogate is applied to grain structures whose grain-size distribution and easy-axis misalignment are not well covered by the training data. It qualitatively reproduces the grain-size dependence of coercivity predicted by the ESW and observed experimentally in sintered NdFeB magnets, but systematically overestimates the coercivity.

\end{abstract}


\end{frontmatter}

\section{Introduction}
Permanent magnets based on \chem{Nd_2Fe_{14}B} underpin the electric motors and generators on which electrified transport and wind power depend. The rare-earth content that gives them their outstanding performance, however, also presents challenges related to supply security~\cite{lewisPerspectivesPermanentMagnetic2013,cuiCurrentProgressFuture2018}.
To minimize rare-earth content while maintaining performance, microstructure optimization becomes attractive. The two figures of merit that matter for a device, the coercive field \hc and the maximum energy product \bhmax, respond very differently to microstructural influences: the energy product is governed largely by the remanence and is therefore strongly influenced by crystallographic texture and by the volume fraction of the magnetic grains, whereas coercivity depends on grain size, grain shape, and the thickness and magnetic state of the intergranular phase. Consequently, it typically reaches only a fraction of the anisotropy field that the intrinsic material properties would permit~\cite{skomskiMagneticAnisotropy2016,banceGrainsizeDependent2014}.

Micromagnetic simulations provide a physics-based means of relating microstructural features, including grain size, shape and phase arrangement, to magnetization reversal and coercivity~\cite{banceHighEnergyProduct2014,sepehriaminMicromagneticSimulationsGrain2014,yiMicromagneticSimulationsGrainShape2016}. However, their computational cost grows rapidly with the simulated volume because accurately capturing magnetization reversal requires discretization at length scales comparable to the exchange length. Reduced-order models based on the embedded Stoner--Wohlfarth (ESW) approximation~\cite{fischbacher2018searching, exl2019magnetic, moustafa2024reduced, kovacs2023physics} lower that cost substantially by simplifying each grain to a uniformly magnetized particle and computing the magnetostatic field analytically from the grains' surface charge contributions. Nevertheless, evaluating the large number of microstructures needed for systematic exploration of the design space remains computationally expensive. A surrogate model that predicts macroscopic magnetic properties, such as coercivity and maximum energy product, directly from microstructural descriptors is therefore needed.

A key requirement for such a surrogate model is an appropriate representation of the microstructure. Convolutional neural networks operating on regular grids have been successfully applied to structure--property linkages~\cite{cecenMaterialStructurepropertyLinkages2018}. However, a polycrystalline microstructure is not naturally represented on a regular grid. Its grains are irregular polyhedra with varying sizes and connectivity, so accurately capturing grain boundaries requires prohibitively fine voxel grids. This limitation matters because grain size and grain boundaries are key design parameters for modern permanent magnets. Coarse voxel-based representation cannot capture individual grains or distinguish grain boundaries below a certain size, while providing no additional information for larger grains. Thus, voxel-based representations introduce an artificial size limit that restricts targeted microstructural design. In contrast, graph neural networks (GNNs) can represent heterogeneous microstructures~\cite{li_effect_2019} and bimodal grain structures resulting from abnormal grain growth~\cite{bittner_normal_2017} without requiring an arbitrary grain-size cutoff. A graph therefore provides a more suitable representation of the microstructure, with grains represented as nodes and shared boundary faces as edges. This representation explicitly preserves grain adjacency, which is central to exchange coupling and influences local magnetostatic interactions~\cite{dai_graph_2023,qin_grainnn_2023,hestroffer_graph_2023}.

In addition, GNNs have been shown to be 35 times more computationally efficient for model training than convolutional neural networks for microstructure volumes of moderate size ($120^3$ voxels, containing 300 grains)~\cite{dai_graph_2021}. We demonstrated previously that a GNN trained on ESW data can predict the coercivity and energy product of \chem{Nd_2Fe_{14}B} polycrystals with useful accuracy~\cite{moustafaGraphNeuralNetworks2025a}. Related efforts have applied physics-informed machine learning directly to micromagnetic energy minimization~\cite{schaffer2023physics, schafferConstraintFreePhysicsinformed2024}. 

Predictive accuracy alone, however, is not enough for a model intended to guide microstructural design. First, one must understand which features actually drive the predictions. A network that predicts coercivity merely by exploiting artifacts of the training distribution does not offer transferable physical insight. Interpretability methods are therefore needed for drawing physical conclusions from learned models~\cite{zhongExplainableMachineLearning2022, trostExplainableMachineLearning2025}. 

Second, one must establish when the predictions can be trusted. This matters most where a surrogate is most valuable, namely when evaluating microstructures that exceed the training distribution, for example, in system size, grain count, or topological complexity. Addressing this requires predictive uncertainty estimates that distinguish irreducible data scatter (aleatoric uncertainty) from the model's lack of knowledge (epistemic uncertainty)~\cite{derkiureghianAleatoryEpistemic2009,hullermeierAleatoricEpistemic2021}. Even where the model cannot extrapolate reliably, knowing which uncertainty estimate to trust allows active-learning workflows to select the most informative structures for simulation, reducing the computational cost of exploring a large microstructural design space.

\begin{figure*}
    \centering
    \includegraphics{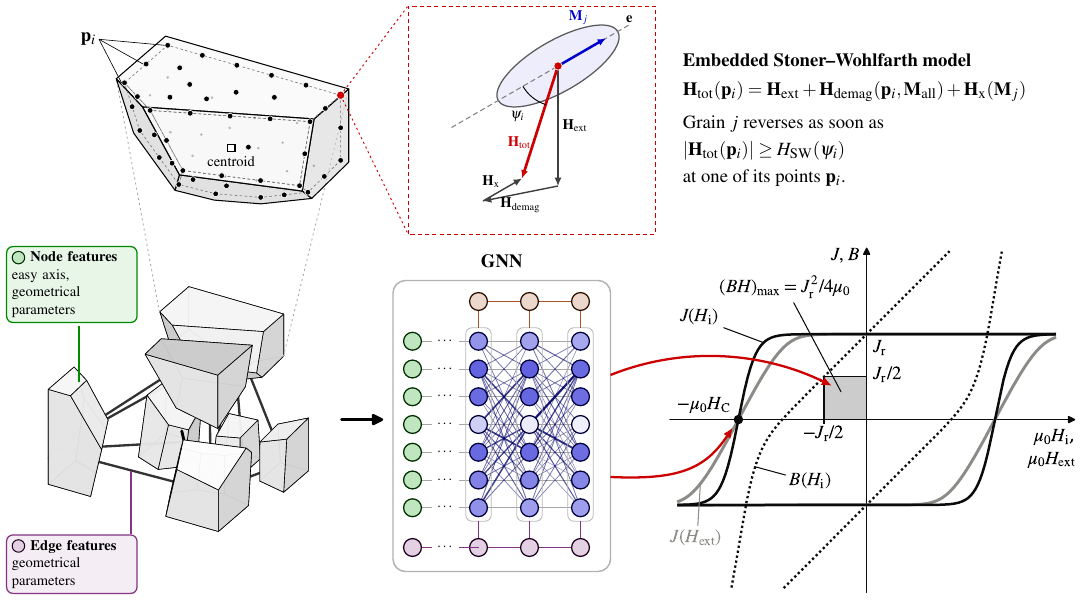}
    \caption{Overview of the approach. Top: the embedded Stoner--Wohlfarth model for one grain. Black dots are its evaluation points $\mathbf{p}_i$, which lie $d\,L_\mathrm{ex}$ inside the grain surface, on the dashed polyhedron. Gray dots lie on the back faces. The square is the centroid, where no exchange field is applied. The red box shows the field sum at one point. Bottom left: the microstructure of Fig.~\ref{fig:tess-to-graph} as a grain graph, with the grains drawn apart. Bottom center: schematic of the edge-centric graph network. Node input features are shown in green, and edge input features and edge states in violet, matching the two feature labels at the left. Dots stand for the layers in between, and each grain exchanges messages only with its neighbors. Bottom right: schematic hysteresis loops. The black curve is the polarization $J$ against the internal field $H_\mathrm{i}$, the gray curve is $J$ against the external field $H_\mathrm{ext}$, and the dotted curve is $B$ against $H_\mathrm{i}$. The red arrows point to the coercive field \hc and the maximum energy product \bhmax{}, shown as the gray square. For an ideal square loop with remanence $J_\mathrm{r}$ and $\mu_0H_\mathrm{C}\ge J_\mathrm{r}/2$, the side of this square is $J_\mathrm{r}/2$, which gives $(BH)_\mathrm{max}=J_\mathrm{r}^2/4\mu_0$. One network is trained per target.}
    \label{fig:gnn-overview}
\end{figure*}

In this work, we tackle both aspects. We train an edge-centric graph network with global state updates on 1612 \chem{Nd_2Fe_{14}B} microstructures generated by Voronoi tessellation~\cite{queyNeper2011} and simulated with the ESW. This extends our earlier approach~\cite{moustafaGraphNeuralNetworks2025a} in three ways: a) the node and edge descriptors are enriched to include the geometry of shared boundary faces, and some of them are made independent of size, as described in Sec.~\ref{ssec:extended-node-features}; b) besides the two graph-level targets, a node-level output predicts the applied field at which each grain switches; and c) the model is evaluated on deliberately withheld generalization structures which exceed the training range in grain count or system size. Fig.~\ref{fig:gnn-overview} gives an overview of the graph-level prediction, from the grain graph to the coercive field \hc and the maximum energy product \bhmax{}.

Gradient-based saliency, aggregated over nodes, edges, and the global state attributes predictions directly to individual descriptors. Predictive uncertainty is quantified by combining an input-dependent (heteroscedastic) variance output with Monte Carlo dropout and deep ensembles. Together, these methods show the accuracy of the surrogate, the microstructural features on which it relies, and where its predictions become unreliable. 

Finally, to evaluate transferability, the surrogate is tested on microstructures whose grain-size distribution and easy-axis misalignment are not well covered by the training data. We show that the model reproduces the characteristic grain-size dependence of coercivity predicted by the ESW, which in turn closely matches experimental measurements from sintered NdFeB magnets.

The manuscript is structured as follows. Sec.~\ref{sec:data} describes how the training data are generated with the ESW, and Sec.~\ref{ssec:ml-dataset} how the microstructures are turned into graphs. Sec.~\ref{sec:methods} presents the graph neural network and the methods for saliency and uncertainty. Sec.~\ref{sec:results} discusses the results, and Sec.~\ref{sec:conclusions} gives the conclusions and an outlook.

\section{Training Data Generation by Embedded Stoner--Wohlfarth Simulation}
\label{sec:data}

To train the GNN, a synthetic dataset of polycrystalline microstructures is generated, covering a broad range of grain counts, grain shapes, aspect ratios, easy-axis orientations, and grain boundary thicknesses. 
Computing macroscopic properties such as coercivity \hc and maximum energy product \bhmax with full micromagnetic finite-element simulations of such large structural ensembles is computationally prohibitive, which motivates the use of a reduced-order model~\cite{moustafa2024reduced}. It gives a faster approximation of these quantities, as described in Sec.~\ref{sec:rom}. The generation pipeline consists of two stages: polycrystalline microstructure geometries are first produced by Voronoi tessellation using the software Neper~\cite{queyNeper2011}, after which the hysteresis response of each microstructure is simulated using the embedded Stoner--Wohlfarth reduced-order model (ESW). To compute the magnetic response efficiently, the ESW relies on a uniform magnetization in each grain and on an analytical formulation of the demagnetizing field, which is explained in Sec.~\ref{ssec:analytical_demag} and used in Sec.~\ref{sec:rom}.

\subsection{Embedded Stoner--Wohlfarth model}
\label{sec:rom}
Training data are generated using the ESW, which simulates the hysteresis response of a polycrystalline microstructure at a fraction of the cost of full micromagnetic finite-element simulations. The ESW has been validated against full micromagnetic simulations~\cite{fischbacher2018searching,moustafa2024reduced,kovacs2023physics}. It estimates the switching field of hard magnetic grains well. This holds for grain sizes from tens of nanometers to micrometers. In the model, the grains are always embedded in a non-magnetic matrix.

In order to compute faster than classical micromagnetic simulations, the following four assumptions are made:
\begin{enumerate}
    \item Grains are treated as uniformly magnetized single-domain particles. This assumes that in hard-magnetic grains, a nucleated reversal quickly spreads through the whole grain.
    \item The coercivity of the grains is governed by the nucleation of reversed domains via the Stoner--Wohlfarth mechanism. These domains nucleate near the grain edges~\cite{kovacs2023physics}.
    \item The intergranular phase is modeled as non-magnetic. It therefore produces no magnetostatic field and the grains are not exchange coupled. This corresponds to sintered \chem{NdFeB} magnets with a non-magnetic, \chem{Nd}-rich grain boundary phase~\cite{sasaki_formation_2016}.
    \item Exchange within a grain is represented by an effective field $\mathbf{H}_\mathrm{x}$ along the grain magnetization, with $\mu_0 H_\mathrm{x}=0.65\,J_\mathrm{s}$.
\end{enumerate}

Each grain is assigned a set of points $\mathbf{p}_i$, which act as nucleation sensors. A grain reverses as soon as the Stoner--Wohlfarth switching condition is met at one of them. The total field $\mathbf{H}_\mathrm{tot}$ at each point is the sum of the external field $\mathbf{H}_\mathrm{ext}$, the demagnetizing field $\mathbf{H}_\mathrm{demag}$, and the exchange field $\mathbf{H}_\mathrm{x}$. The external field is the same everywhere and is ramped from $8$\,T to $-8$\,T. Field values given in tesla throughout this work are values of $\mu_0 H$. The demagnetizing field differs from point to point and is computed analytically for the current magnetization state, as in Sec.~\ref{ssec:analytical_demag}. The exchange field mimics how neighboring moments within the grain hold off reversal. It is the same at all points of a grain, but it is not applied at the centroid.

To place the points $\mathbf{p}_i$, each polyhedral grain is shrunk inwards by $d\,L_\mathrm{ex}$ along its surface normals. Here $L_\mathrm{ex}=\sqrt{\ax/(\mu_0 M_\mathrm{s}^2)}$ is the exchange length, \ax the exchange stiffness constant, $\mu_0$ the vacuum permeability, $M_\mathrm{s}$ the saturation magnetization, and $d=1.44$ a parameter fitted to micromagnetic results for single cubic grains~\cite{kovacs2023physics}. The nodes of a triangular surface mesh on the shrunk grain, together with the grain centroid, form the points of that grain. The offset follows from the second assumption. It also avoids the edges and corners themselves, where the demagnetizing field diverges but exchange cancels its effect~\cite{rave_corners_1998}.

The magnetization vector of each grain before and after the reversal is computed analytically, following the work of Wood~\cite{wood_exact_2009}.
At each point $\mathbf{p}_i$ of grain $j$, the total local field is
\begin{equation}
\label{eq:Htot}
\mathbf{H}_\mathrm{tot}(\mathbf{p}_i) = \mathbf{H}_\mathrm{ext}
+ \mathbf{H}_\mathrm{demag}(\mathbf{p}_i,\mathbf{M}_\mathrm{all})
+ \mathbf{H}_\mathrm{x}(\mathbf{M}_j).
\end{equation}
The demagnetizing field depends on the position and on the magnetizations $\mathbf{M}_\mathrm{all}$ of all grains. The exchange field depends only on the magnetization $\mathbf{M}_j$ of grain $j$. At each evaluation point the angle $\psi_i$ between $\mathbf{H}_\mathrm{tot}(\mathbf{p}_i)$ and the magnetocrystalline easy axis of the grain determines the local Stoner--Wohlfarth (SW) switching field~\cite{stoner_mechanism_1948}:
\begin{equation}
\label{eq:Hsw}
H_{\mathrm{SW},i} = f(\psi_i)\,H_\mathrm{N}, \qquad f(\psi) = \frac{1}{\bigl(\cos^{2/3}\!\psi + \sin^{2/3}\!\psi\bigr)^{3/2}},
\end{equation}
where $H_\mathrm{N} = 2K_1/(\mu_0 M_\mathrm{s})$ is the ideal nucleation field~\cite{kronmuller_micromagnetism_2003}, the anisotropy field of the material. 

With these prerequisites, grain $j$ reverses as soon as $|\mathbf{H}_\mathrm{tot}(\mathbf{p}_i)| \ge H_{\mathrm{SW},i}$ at any of its evaluation points $\mathbf{p}_i$. Here, $i$ labels evaluation points and $j$ labels grains. The external field is swept from $+8$\,T to $-8$\,T in steps of $5$\,mT, yielding the full demagnetization curve (Fig.~\ref{fig:gnn-overview}, bottom right). The per-grain nucleation field $H_{\mathrm{nuc},j}$ is the magnitude of the external field at which grain $j$ reverses.

\begin{table}[t]
    \centering
    \small
    \caption{Field definitions, only $H_{\mathrm{nuc},j}$ is a GNN target.}
    \label{tab:rom-fields}
    \begin{tabular}{@{}lp{3.3cm}p{2.5cm}@{}}
        \toprule
        Symbol & Meaning & Depends on \\
        \midrule
        $H_\mathrm{N}$ & ideal nucleation field & material only \\
        $H_{\mathrm{SW},i}$ & local switching threshold at $\mathbf{p}_i$ & material and $\psi_i$ \\
        $H_{\mathrm{nuc},j}$ & external field at which grain $j$ reverses & whole microstructure \\
        \bottomrule
    \end{tabular}
\end{table}

Tab.~\ref{tab:rom-fields} distinguishes $H_{\mathrm{nuc},j}$ from the local switching field $H_{\mathrm{SW},i}$ and the ideal nucleation field $H_\mathrm{N}$.

The maximum energy product \bhmax{} is the largest value of $-BH_\mathrm{i}$ on the $B(H_\mathrm{i})$ curve in Fig.~\ref{fig:gnn-overview}, where the internal field $H_\mathrm{i}=H_\mathrm{ext}-J/(3\mu_0)$ accounts for the demagnetizing factor $1/3$ of the cubic simulation domain. Here $J$ is the polarization of the magnet. It is the mean polarization of the magnetic grains times $f_\mathrm{mag}$, the volume fraction of these grains in the domain. The value for $f_\mathrm{mag}=1$ is called $(BH)^{*}_\mathrm{max}$. For all microstructures, \bhmax{} is within $2\,\%$ of $f_\mathrm{mag}^{2}\,(BH)^{*}_\mathrm{max}$.


\subsection{Analytical demagnetizing field}
\label{ssec:analytical_demag}
Accurate evaluation of the demagnetizing field is a prerequisite for generating a physically reliable training dataset. The dataset consists of polycrystalline structures in which each grain is represented as a uniformly magnetized convex polyhedron separated from its neighbors by a non-magnetic intergranular phase. For a multi-grain structure in which each grain $j$ carries a uniform magnetization $\mathbf{M}_j$, the demagnetizing field at an observation point $\mathbf{p}$ is given by~\cite{exl2019magnetic,moustafaGraphNeuralNetworks2025a}
\begin{equation}
\label{eq:hdmg}
\mathbf{H}_\mathrm{demag}(\mathbf{p}) = \frac{1}{4\pi} \sum_j \sum_k \int_{S_{jk}} \frac{\mathbf{n}_{jk} \cdot \mathbf{M}_j}{\|\mathbf{p} - \mathbf{p}'\|^3} (\mathbf{p} - \mathbf{p}') \, dS',
\end{equation}
where $S_{jk}$ is the $k$-th planar facet of grain $j$ and $\mathbf{n}_{jk}$ its outward unit normal, and $\mathbf{p}'$ denotes the source point on $S_{jk}$.  This representation follows from the standard magnetostatic equivalence between the field of a uniformly magnetized body and that of a fictitious surface distribution of magnetic pole density $\sigma_{jk} = \mathbf{n}_{jk} \cdot \mathbf{M}_j$ on its bounding faces. Because $\sigma_{jk}$ is spatially constant on each facet, the integrand in Eq.~\eqref{eq:hdmg} factors into a product of $\sigma_{jk}$ and a purely geometric surface integral. Following Guptasarma and Singh~\cite{guptasarma_new_1999,singhNewMethodFast2001}, each facet is triangulated, after which each triangular integral is analytically reduced to a solid angle and a set of scalar line integrals along the edges. The solid angle is computed with the numerically stable formula of van Oosterom and Strackee~\cite{van_oosterom_solid_1983}. This yields a closed-form result that is exact at any observation point and requires no coordinate transformations. The total demagnetizing field is assembled by summing these contributions, weighted by the local pole density $\sigma_{jk}$, over all triangulated surface elements of each polyhedral grain. The resulting computational cost scales with the number of surface elements rather than volume elements~\cite{moustafa2024reduced}.

To reduce computation time and memory requirements further, this summation is accelerated using hierarchical matrices as implemented in h2tools~\cite{mikhalevOseledets2016}. Contributions of nearby surface triangles are computed exactly, while those of distant groups of triangles are approximated by low-rank matrices.



\section{Description of data, features and labels}
\label{ssec:ml-dataset}

\subsection{Microstructure as graph}
\label{ssec:graph-representation}
\begin{figure}
    \centering
    \includegraphics[width=0.95\linewidth]{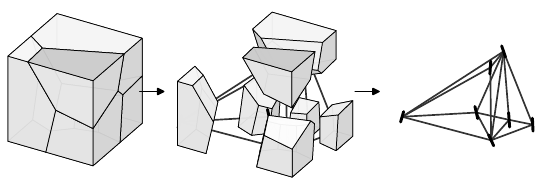}
    \caption{From microstructure to graph. Left: Voronoi-tessellated polycrystalline microstructure, generated by Neper~\cite{queyNeper2011}. Center: exploded view, with grains connected by the adjacency graph. Right: the resulting graph $G=(V,E)$ used as GNN input.}
    \label{fig:tess-to-graph}
\end{figure}

The coercive field \hc and the maximum energy product $(BH)^{*}_\mathrm{max}$ -- computed with the model described in Sec.~\ref{sec:rom} -- serve as graph-level targets, while the external field at which grain $j$ reverses serves as node-level target for the graph neural network. A grain structure is presented to the machine learning algorithm as a graph $G=(V,E)$, where $V$ is the node (grain) set and $E$ is the edge set connecting the local neighborhood of each grain. Each node $i\in V$ carries node features $\mathbf{x}_i$, each edge $(i,j)\in E$ carries edge features $\mathbf{e}_{ij}$, and graph-level information is collected in a global feature vector $\mathbf{u}$. Fig.~\ref{fig:tess-to-graph} illustrates the construction, from the tessellated microstructure to the adjacency graph used as network input.

Each grain (node) is described by the following geometric descriptors which are extracted from the polycrystalline microstructure generated by Neper~\cite{queyNeper2011}:
\begin{itemize}
\item grain volume $\Omega$, 
\item total grain-edge length $L$ (the summed length of all edges of the grain polyhedron, not to be confused with the domain edge length $l_d$), 
\item equivalent diameter $d_\mathrm{eq}$, computed as the diameter of a sphere of equivalent volume and given in units of the domain edge length $l_d$,
\item sphericity $\Psi$, the ratio of an equivalent-volume sphere's surface area to the surface area of the polyhedron,
\item minimum, maximum, and average dihedral angle, a dihedral angle is defined as the angle between two intersecting faces of a polyhedron, together with the
\item magnetocrystalline easy axis assigned to the grain, supplied as a Cartesian unit vector $\mathbf{e}_i$.
\end{itemize}
The misalignment angle $\theta_i=\arccos|e_{i,z}|$ between a grain's magnetocrystalline easy axis and the externally applied field axis is not itself a feature, but is used throughout the analysis below. The size descriptors enter the model in the scale-aware form discussed in Sec.~\ref{ssec:extended-node-features} rather than as absolute quantities. The intrinsic material parameters -- $K_1=4.9\times10^6\,\mathrm{J/m^3}$, saturation polarization $J_\mathrm{s}=1.61\,\mathrm{T}$, and exchange stiffness constant $\ax=8\times10^{-12}\,\mathrm{J/m}$ -- were used, but not varied, therefore do not serve as features in the GNN.

Edges are defined by the grain-adjacency graph: two grains are connected if they share a boundary face. The geometry of each shared boundary face provides the edge feature set introduced in Sec.~\ref{ssec:extended-node-features}.

No absolute grain coordinates are used. Positions enter only as vectors between neighboring grains in the edge features (Tab.~\ref{tab:features}), so the predictions do not depend on the choice of the coordinate origin.

\subsection{Features}
\label{ssec:extended-node-features}

Each node $i$, representing a grain, has ten features which are listed in Tab.~\ref{tab:features}. 

The grain volume $\Omega_i$ is rescaled to its logarithm $\ln\Omega_i$, which reduces the nine orders of magnitude of this feature to a narrow numerical range and reflects the logarithmic dependence of coercivity on grain size in hard magnets~\cite{ramesh1988reversal}. The total grain-edge length enters only through the ratio $L/\Omega^{1/3}$, which is invariant under a uniform rescaling of the microstructure. Based on the correlation analysis (see~\ref{ssec:feature-correlations}), the total grain surface area $S$ is omitted from the input features because it strongly correlates with grain volume $\Omega$ and grain-edge length $L$, offering no independent information. Furthermore, the magnetocrystalline easy axis is supplied as a unit vector rather than as the polar and azimuthal angle pair $(\theta,\phi)$, measured from the $z$ axis. This has the advantage that the orientation transforms as a vector under a rotation of the coordinate frame and no discontinuities are introduced. The model is not invariant under rotations or under flipping the easy axis. All features except the easy axis are standardized with the mean and standard deviation of the training set. The three components of each edge vector share one mean and one standard deviation.

The grain boundary thickness $t_\mathrm{gb}$ enters the GNN as a global feature vector since the current implementation of the ESW allows only constant grain boundary thickness within one polycrystalline microstructure. 

\begin{figure}
\centering
\includegraphics{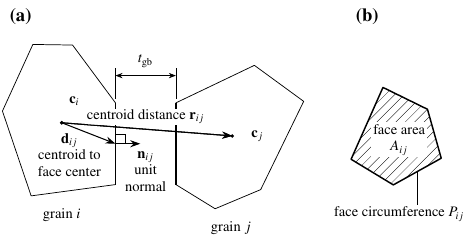}
\caption{The selected edge features, described in Tab.~\ref{tab:features}. (a) Cross section through two grains (not to scale) to visualize the three vectors which are selected edge features as well as the grain boundary. (b) Top-view of the shared face with illustration of its area and circumference.}
\label{fig:edge-features}
\end{figure}

The edge feature selection listed in Tab.~\ref{tab:features} and illustrated in Fig.~\ref{fig:edge-features} directly reflects the magnetostatic formulation in Eq.~\eqref{eq:hdmg}. Because the demagnetizing field arises from surface integrals over bounding facets weighted by $\mathbf{n}\cdot\mathbf{M}$, the facet area $A_{ij}$  and unit normal $\mathbf{n}_{ij}$ govern the magnetostatic coupling across the shared boundary. Together with the relative vector $\mathbf{d}_{ij}$, they determine the solid angle of the face as seen from the grain centroid.

\begin{table}
    \centering
    \small
    \caption{Features supplied to the network. Edge features are expressed with respect to their source grain $i$, and every adjacency is represented in both directions. $\mathbf{c}_i$ is the centroid of grain $i$, taken as the mean of its vertex positions. The center of a face is defined in the same way. Unless stated otherwise, lengths are in nm, areas in nm$^2$, volumes in nm$^3$, and angles in degrees. The $1$ in $\ln(1+A_{ij})$ and $\ln(1+P_{ij})$ is $1$\,nm$^2$ and $1$\,nm.}
    \label{tab:features}
    \begin{tabular}{llc}
    \toprule
        symbol & quantity & comp. \\
        \midrule
        \multicolumn{3}{l}{node features} \\
        $\mathbf{e}_i$ & magn. easy axis, Cartesian unit vector & 3 \\
        $\ln\Omega_i$ & logarithmic grain volume & 1 \\
        $L_i/\Omega_i^{1/3}$ & dimensionless edge-length ratio & 1 \\
        $d_{\mathrm{eq},i}$ & equivalent diameter, in units of $l_d$ & 1 \\
        $\Psi_i$ & sphericity & 1 \\
        $\alpha^{\max}_i,\alpha^{\min}_i,\bar{\alpha}_i$ & dihedral angles of the grain polyhedron & 3 \\
        \midrule
        \multicolumn{3}{l}{edge features} \\
        $\mathbf{r}_{ij}$ & centroid distance $\mathbf{c}_j-\mathbf{c}_i$ & 3 \\
        $\mathbf{d}_{ij}$ & centroid of $i$ to center of the shared face & 3 \\
        $\mathbf{n}_{ij}$ & unit normal of the shared face & 3 \\
        $\ln(1+A_{ij})$ & log shared-face area & 1 \\
        $\ln(1+P_{ij})$ & log shared-face circumference & 1 \\
        \midrule
        \multicolumn{3}{l}{global features} \\
        $t_\mathrm{gb}$ & grain boundary thickness & 1 \\
        \bottomrule
    \end{tabular}
\end{table}

\subsection{Prediction targets}
\label{ssec:targets}
Each graph has two graph-level targets, the coercive field \hc and the maximum energy product $(BH)^{*}_\mathrm{max}$. Both are taken from the simulated demagnetization curve (Sec.~\ref{sec:rom}). $(BH)^{*}_\mathrm{max}$ is the value for $f_\mathrm{mag}=1$, that is, per volume of the magnetic grains. The non-magnetic intergranular phase takes a median of $16\,\%$ of the simulation domain and up to $64\,\%$. The \bhmax{} of the magnet is lower by the factor $f_\mathrm{mag}^{2}$. The node-level target is the nucleation field $H_{\mathrm{nuc},j}$ of every grain $j$, taken from the recorded switching sequence. Every grain reverses during the field sweep, so every node has a label.


\subsection{Parameter ranges}
\label{ssec:param-ranges}
\begin{figure}
\centering
\includegraphics{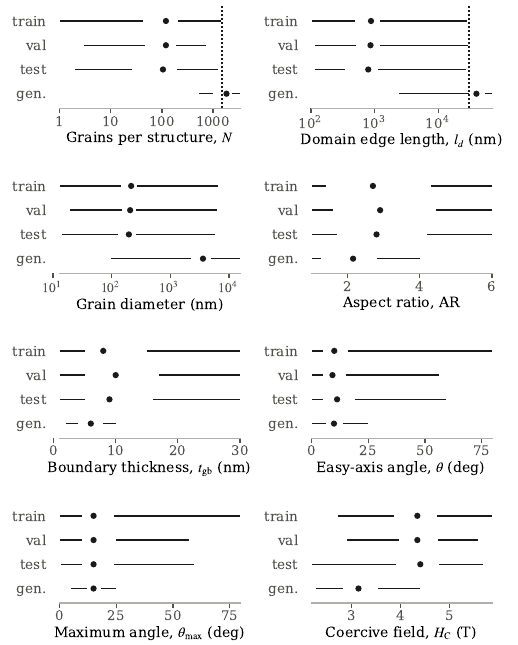}
\caption{Microstructure parameters and coercive field of the 1612 generated microstructures, for the training, validation, test and generalization sets (Sec.~\ref{ssec:data-partitioning}). The dot marks the median, the gap around it the middle $50\,\%$, and the lines run to the minimum and maximum. The dotted lines mark the thresholds of the generalization set. Grain diameter and easy-axis angle are taken over all 370\,021 grains, the other quantities over the microstructures.}
\label{fig:dataset-density}
\end{figure}

1612 polycrystalline microstructures were generated by Voronoi tessellation with Neper~\cite{queyNeper2011} and evaluated with the ESW. Fig.~\ref{fig:dataset-density} shows the distribution of microstructural parameters and of the coercive field. The grain aspect ratio $\mathrm{AR}$ is the elongation of the grains along the applied-field axis $z$, where $\mathrm{AR}=1$ corresponds to equiaxed grains. The dataset is obtained with a systematic sweep over aspect ratio and grain boundary thickness. The upper range extends beyond typical grain boundary thicknesses to effectively model thicker, non-magnetic secondary phases. The magnetocrystalline easy axis of each grain is sampled uniformly over the solid angle of a spherical cap of half-angle $\theta_{\max}$ about the z-axis, which coincides with the applied-field direction.

\subsection{Training, validation, test and generalization sets}
\label{ssec:data-partitioning}
Each microstructure is translated into one graph. In the following, we refer to these data simply as graphs, in which each node represents one grain.

The 1612 graphs are split once, before training, into four separate sets (Tab.~\ref{tab:dataset-splits}). First, all graphs that exceed 1500 nodes or a domain edge length of \qty{30}{\micro\metre} are withheld from model training. These 88 graphs form the generalization set. The remaining 1524 graphs have at most 1461 nodes each and a domain edge length of at most \qty{29.2}{\micro\metre}, so every generalization graph exceeds this range in node count, system size, or both. The remaining graphs are shuffled with a fixed random seed and split 75\,\%/10\,\%/15\,\% into training, validation and test sets. The validation set is used for early stopping, learning-rate scheduling and model selection. The test and generalization sets enter neither the training loss nor model selection. All models in this work, including every member of the deep ensemble (Sec.~\ref{ssec:uq-method}), use this split. Results for the 57 generalization graphs with more than 1500 nodes are reported separately as gen. set ($N>1500$); the other 31 exceed only the domain-size limit.

\begin{table*}
\centering
\small
\caption{Data split used throughout this work. The generalization set is selected deterministically by the stated condition before the remaining graphs are split at random ($75\,\%/10\,\%/15\,\%$, fixed seed). $n$ is the number of graphs and $N$ the number of grains, or nodes, per graph.}
\label{tab:dataset-splits}
\begin{tabular}{llrrrr}
\toprule
Set & Selection & $n$ & $N$ & $l_d$ (\textmu m) & \hc (T) \\
\midrule
Training       & random $75\,\%$ & 1143 & 1--1461  & 0.10--28.4 & 2.71--5.86 \\
Validation     & random $10\,\%$ & 152  & 3--724   & 0.12--29.2 & 2.91--5.58 \\
Test           & random $15\,\%$ & 229  & 2--1257  & 0.11--27.5 & 2.19--5.68 \\
Generalization & $N>1500$ or $l_d>30$\,\textmu m & 88 & 527--3389 & 2.40--69.1 & 2.28--4.38 \\
\bottomrule
\end{tabular}
\end{table*}



\section{Graph Neural Network Model and Analysis Methods}
\label{sec:methods}

The baseline GNN architecture introduced in~\cite{moustafaGraphNeuralNetworks2025a} represents each microstructure as a graph of grains and maps node and edge features to macroscopic magnetic properties through a sequence of an embedding layer, one edge-conditioned convolutional layer, global mean pooling, and three fully connected decoder layers trained with an AdamW optimizer and Huber loss.  In the present work we introduce an edge-centric GNN encoder that is suited to our data.


\subsection{Edge-centric Graph Network encoder with global state updates}\label{sec:gnn-arch}

Let \(G=(V,E)\) be a directed graph with node features \(\mathbf{x}_i \in \mathbb{R}^{d_x}\), edge features \(\mathbf{e}_{ij} \in \mathbb{R}^{d_e}\), and an optional graph-level feature vector \(\mathbf{u} \in \mathbb{R}^{d_u}\). Throughout this section, every symbol \(\mathbf{\Theta}\) denotes an affine transformation, i.e., a matrix multiplication followed by the addition of a constant vector, \(\mathbf{\Theta}\mathbf{v}\equiv\mathbf{W}\mathbf{v}+\mathbf{b}\). The entries of the weight matrix \(\mathbf{W}\) and of the bias vector \(\mathbf{b}\) are learned. It is also commonly called a linear layer with bias.

The raw node, edge, and graph features are first embedded into learned vector representations, called embeddings, of dimensions \(d_x'\), \(d_e'\), and \(d_u'\), respectively, by multilayer perceptrons (MLPs),

\begin{equation}
\mathbf{x}_i^{(0)}=\mathrm{MLP}_x(\mathbf{x}_i),
\end{equation}
\begin{equation}
\mathbf{e}_{ij}^{(0)}=\mathrm{MLP}_e(\mathbf{e}_{ij}),
\end{equation}

\begin{equation}
\mathbf{u}^{(0)}=\mathrm{MLP}_u(\mathbf{u}).
\end{equation}
If no graph-level features are available, we set
\begin{equation}
\mathbf{u}^{(0)}=\mathbf{0}.
\end{equation}
Let
\[
\mathbf{x}_i^{(\ell)} \in \mathbb{R}^{d_x'},
\qquad
\mathbf{e}_{ij}^{(\ell)} \in \mathbb{R}^{d_e'},
\qquad
\mathbf{u}^{(\ell)} \in \mathbb{R}^{d_u'}
\]
denote the node, edge, and graph embeddings at layer \(\ell\), respectively.

For each directed edge \((i,j)\in E\), an edge message is computed from the source node embedding, destination node embedding, and current edge embedding,
\begin{equation}
\mathbf{m}_{ij}^{(\ell)}=\mathbf{\Theta}_s^{(\ell)} \mathbf{x}_i^{(\ell)}+\mathbf{\Theta}_d^{(\ell)} \mathbf{x}_j^{(\ell)}+\mathbf{\Theta}_e^{(\ell)} \mathbf{e}_{ij}^{(\ell)}.
\end{equation}
For every node \(i\), incoming messages are aggregated by mean pooling,
\begin{equation}
\label{eq:msg-agg}
\bar{\mathbf{m}}_i^{(\ell)}=\frac{1}{|\mathcal N^{-}_i|}\sum_{j \in \mathcal N^{-}_i}\mathbf{m}_{ji}^{(\ell)},
\end{equation}
where $\mathcal N^{-}_i=\{\, j \in V \mid (j,i)\in E \,\}$ denotes the set of incoming neighbors of node \(i\).

The aggregated message is combined with the graph embedding to compute a node update,
\begin{equation}
\mathbf{z}_i^{(\ell)}=\mathbf{\Theta}_m^{(\ell)}\bar{\mathbf{m}}_i^{(\ell)}+\mathbf{\Theta}_u^{(\ell)}\mathbf{u}^{(\ell)}.
\end{equation}
The edge embeddings are updated through a residual connection,
\begin{equation}
\mathbf{e}_{ij}^{(\ell+1)}=\mathbf{e}_{ij}^{(\ell)}+\sigma\!\left(\mathbf{m}_{ij}^{(\ell)}\right),
\end{equation}
where \(\sigma(\cdot)\) denotes the activation function. In all our experiments, we use the SiLU activation function.

To update the graph-level representation, node updates are pooled over all nodes in the graph,
\begin{equation}
\label{eq:node-pool}
\bar{\mathbf{z}}^{(\ell)}=\frac{1}{|V|}\sum_{i \in V}\mathbf{z}_i^{(\ell)},
\end{equation}
and used to compute
\begin{equation}
\mathbf{u}^{(\ell+1)}=\mathbf{u}^{(\ell)}+\sigma\!\left(\mathbf{\Theta}_g^{(\ell)}\bar{\mathbf{z}}^{(\ell)}\right).
\end{equation}

Finally, node embeddings are also updated using a residual connection,
\begin{equation}
\mathbf{x}_i^{(\ell+1)}=\mathbf{x}_i^{(\ell)}+\sigma\!\left(\mathbf{z}_i^{(\ell)}\right).
\end{equation}

The encoder consists of \(K\) stacked layers of the above form and returns the final node, edge, and graph embeddings
\(\mathbf{x}_i^{(K)}\), \(\mathbf{e}_{ij}^{(K)}\), and
\(\mathbf{u}^{(K)}\), respectively.

The trainable parameters consist of the node, edge and global embedding networks
\(\mathrm{MLP}_x : \mathbb{R}^{d_x} \to \mathbb{R}^{d_x'}\),
\(\mathrm{MLP}_e : \mathbb{R}^{d_e} \to \mathbb{R}^{d_e'}\) and \(\mathrm{MLP}_u : \mathbb{R}^{d_u} \to \mathbb{R}^{d_u'}\), as well as the affine transformations

\[
\mathbf{\Theta}_s^{(\ell)} \in \mathbb{R}^{d_e' \times d_x'}, \qquad
\mathbf{\Theta}_d^{(\ell)} \in \mathbb{R}^{d_e' \times d_x'}, \qquad
\mathbf{\Theta}_e^{(\ell)} \in \mathbb{R}^{d_e' \times d_e'},
\]

\[
\mathbf{\Theta}_m^{(\ell)} \in \mathbb{R}^{d_x' \times d_e'}, \qquad
\mathbf{\Theta}_u^{(\ell)} \in \mathbb{R}^{d_x' \times d_u'}, \qquad
\mathbf{\Theta}_g^{(\ell)} \in \mathbb{R}^{d_u' \times d_x'},
\]
which are learned independently for each layer \(\ell=0,\ldots,K-1\).
We denote the application of the encoder to graph \(G\) with
\begin{equation}
(\mathbf X', \mathbf E', \mathbf u')=\mathrm{Enc}(G).
\end{equation}
Prediction of graph labels can then simply be performed by predicting the label from the encoded graph state $\mathbf u'$ and node level predictions can use the node features $\mathbf X'$.

\subsection{Prediction of graph labels}
The model uses an encoder as described in Sec.~\ref{sec:gnn-arch} and uses the global latent embedding vector $\mathbf u'$ for the prediction, i.e., for a graph $G$,
\begin{equation}
    \begin{aligned}
        (\mathbf X', \mathbf E', \mathbf u')=\mathrm{Enc}(G).    \\
        (BH)_{\mathrm{max}}^{*,\mathrm{pred}} = \mathbf \Theta_G \mathbf u',
    \end{aligned}
\end{equation}
where $\mathbf \Theta_G: \mathbb{R}^{d_u'} \rightarrow \mathbb{R}$ is an affine readout layer. We use an encoder architecture with 6 convolutional layers ($K=6$), node embedding dimension $d_x' =50$, edge embedding dimension $d_e'=25$, global embedding dimension $d_u'=150$ ($d_u'=200$ for the coercivity model), and perform dropout on node embeddings after each but the last convolutional layer with a rate of $10\,\%$. Dropout randomly sets this fraction of their entries to zero during training, which reduces overfitting. An AdamW optimizer is used with an initial learning rate of $1\times10^{-3}$ and weight decay of $1\times10^{-5}$. The batch size is $32$. The $(BH)^{*}_\mathrm{max}$ model minimizes the Huber loss with $\delta=1$ on the standardized labels. The coercivity model also predicts a variance and therefore minimizes the Gaussian negative log-likelihood of Eq.~\eqref{eq:gaussian-nll} (Sec.~\ref{ssec:uq-method}). The learning rate is reduced on plateau, and training is stopped if the learning rate reaches $1\times10^{-4}$ or if there was no improvement for $\num{200}$ epochs.

\subsection{Prediction of node labels}
\label{ssec:node-pred}
Instead of computing graph-level predictions, GNNs can also be used for node-level prediction tasks. For instance, predicting the nucleation field $H_{\mathrm{nuc},j}$ of every node $j=1,\dots,|V|$ of a graph $G$ is such a task. For this task, the affine map is applied to the node embedding instead of the global embedding,
\begin{equation}
    \begin{aligned}
        (\mathbf X', \mathbf E', \mathbf u')=\mathrm{Enc}(G).    \\
        \mathbf{H}_\mathrm{nuc}^{\mathrm{pred}} = (\mathbf \Theta_N \mathbf X'^T)^T,
    \end{aligned}
\end{equation}
where $\mathbf \Theta_N: \mathbb{R}^{d_x'} \rightarrow \mathbb{R}$ is a trainable affine map acting on the node embedding. The training loss is then just averaged over all node predictions. We use a similar encoder architecture as for the previous tasks with $K=6$ layers, but with larger embedding dimensions $d_x'=150$, $d_e'=50$, and $d_u'=50$ to give the node-level task more capacity. Dropout and optimizer settings are the same, but this model is trained with a mean squared error loss and a batch size of $16$.

\subsection{Saliency-based feature importance analysis}\label{sec:saliency}

To get more insights into the model's decisions, it can be useful to compute feature importances. However, for GNNs, especially for our edge-centric model, computing such metrics is not as straightforward as for models that operate on tabular data. Computing a simple permutation feature importance is easily done, but the permutation of individual features across the whole dataset would produce unrealistic out-of-distribution graphs, which would greatly bias the estimated feature effect on the prediction. The same is true for partial dependence plots. Saliency maps, on the other hand, are easily obtainable and can be used to compute the average sensitivity of the model output to certain features.
Let \(f(G)\) denote the scalar output of the network for a graph \(G\). The sensitivity of the prediction with respect to an input feature is quantified by the magnitude of the corresponding gradient,
\begin{equation}
I(x)=\left|\frac{\partial f(G)}{\partial x}\right|.
\end{equation}
Large values indicate that small perturbations of the corresponding feature produce a strong change in the model output.

For a global feature importance analysis, the saliency values are aggregated over all occurrences of a feature within each graph. For a node feature \(x_{ik}\), the graph-level importance of feature \(k\) is defined as
\begin{equation}
I_k^{\mathrm{node}}=\frac{1}{|\mathcal{D}|}\sum_{G\in\mathcal{D}}\sum_{i\in V_G}\left| \frac{\partial f(G)}{\partial x_{ik}} \right|,
\end{equation}
where \(\mathcal{D}\) denotes the dataset and \(V_G\) is the set of nodes of graph \(G\). Analogously, the importance of an edge feature \(e_{ij,k}\) is computed as
\begin{equation}
I_k^{\mathrm{edge}}=\frac{1}{|\mathcal{D}|}\sum_{G\in\mathcal{D}}\sum_{(i,j)\in E_G}\left|\frac{\partial f(G)}{\partial e_{ij,k}}\right|.
\end{equation}
For graph-level features, the importance is directly obtained as
\begin{equation}
I_k^{\mathrm{global}}=\frac{1}{|\mathcal{D}|}\sum_{G\in\mathcal{D}}\left|\frac{\partial f(G)}{\partial u_k}\right|.
\end{equation}

The summation over nodes and edges is used because the graph prediction depends on the complete graph structure. The resulting quantity measures the total sensitivity of the prediction to all occurrences of a given feature. Using an average over individual nodes or edges would introduce a dependence on graph size because the gradients are affected by the normalization operations in the graph aggregation layers. In particular, the encoder uses mean aggregation of the incoming messages, Eq.~\eqref{eq:msg-agg}, and mean pooling over the nodes, Eq.~\eqref{eq:node-pool}.
Consequently, individual feature gradients naturally depend on the number of
nodes and edges participating in these averages. Summing the saliency values
within each graph compensates for this normalization and provides an estimate
of the total contribution of a feature to the graph prediction.

To find the easy-axis configuration that maximizes the model output, we optimize the easy-axis features $\mathbf{e}_i$ of all nodes of a graph while all other features stay fixed,
\begin{equation}\label{eq:ea_opt}
\{\mathbf{e}_i^{*}\}_{i\in V}=\underset{\{\mathbf{e}_i\}_{i\in V}}{\operatorname{arg\,max}}\;f\!\left(G(\{\mathbf{e}_i\}_{i\in V})\right),
\end{equation}
subject to
\begin{equation}
\|\mathbf{e}_i\|_2=1,
\qquad i=1,\ldots,|V|.
\end{equation}
We solve this with projected gradient descent, using the Adam optimizer with a learning rate of $1\times10^{-3}$ and 1500 steps.



\subsection{Uncertainty quantification}
\label{ssec:uq-method}

While GNNs offer a powerful framework for mapping microstructural topology to macroscopic magnetic properties, purely deterministic machine learning models inherently lack mechanisms to express doubt~\cite{guoCalibration2017}. A bare point estimate does not show its own reliability, which is most problematic for microstructures far from the training distribution, where predictions may be the least accurate~\cite{ovadiaTrust2019}. In the context of permanent magnet design, where experiments and micromagnetic simulations are highly resource-intensive, evaluating the model confidence is beneficial. 

Uncertainty quantification (UQ) provides information on the reliability of machine learning predictions. It helps to identify designs whose predicted properties may be wrong. To capture the predictive uncertainty of the model, we explore and compare two established approximate Bayesian inference techniques: Deep Ensembles~\cite{lakshminarayananSimpleScalable2017} and Monte Carlo (MC) Dropout~\cite{galDropout2016}. Both yield, for a single input graph $G$, a set of $M$ predictions $\{y_m\}_{m=1}^{M}$, coming from $M$ slightly different individual models, from which we take the predictive mean as the estimate of the target and the variance of the predictions as an estimate of the epistemic (model) uncertainty,
\begin{equation}
    \label{eq:mc-moments}
    \begin{aligned}
        \mu(G) &= \frac{1}{M}\sum_{m=1}^{M} y_m, \\
        \sigma^2_\mathrm{epi}(G) &= \frac{1}{M}\sum_{m=1}^{M}\left(y_m-\mu(G)\right)^2 = \mathrm{Var}_m\!\left[y_m\right] ;
    \end{aligned}
\end{equation}
a single point-predicting network has no mechanism to express anything else. The two methods differ only in how the $M$ predictions are generated. Deep Ensembles train $M$ GNN models independently with different random weight initializations and data shuffling, while MC Dropout keeps dropout active during prediction and performs $M$ stochastic forward passes through a single trained network.

For MC Dropout, we use the dropout rate of the trained model ($p=0.1$, applied between the encoder layers) and $M=30$ forward passes. The Deep Ensemble has $M=5$ members, trained on the same data split. It is evaluated with dropout disabled, so its epistemic term comes only from the disagreement between members.

This epistemic estimate, however, ignores a second source of uncertainty. The two carry different implications for model reliability and for guiding further data acquisition, and it is important to distinguish them~\cite{derkiureghianAleatoryEpistemic2009,hullermeierAleatoricEpistemic2021}. Aleatoric uncertainty is the component that is irreducible \emph{given the input representation available to the model}: because each microstructure is reduced to a finite graph of geometric and orientational descriptors (Sec.~\ref{ssec:ml-dataset}), two microstructures with near-identical node, edge, and global features can still correspond to different true 3D geometries and therefore yield different simulated \hc computed with the ESW. No amount of additional training data expressed with the same features can reduce aleatoric uncertainty; only a richer feature set could. Epistemic uncertainty, in contrast, reflects the model's lack of knowledge due to limited or unevenly distributed training data. For instance, in regions of the design space that are sparsely sampled, epistemic uncertainty is, in principle, reducible by acquiring additional relevant training data. This helps guide active learning, where new training data should be generated in regions with high epistemic uncertainty.

To make the aleatoric component explicit, the coercivity model is extended with a second output head, i.e., an additional output of the network, that predicts, alongside the mean property estimate $\mu(G)$, an input-dependent aleatoric variance $\sigma^2_\mathrm{ale}(G)$. The loss is changed from Huber loss to a heteroscedastic Gaussian negative log-likelihood (NLL) loss~\cite{nixEstimatingMean1994,kendallWhatUncertainties2017}:
\begin{equation}
\label{eq:gaussian-nll}
\mathcal{L}_\mathrm{NLL} = \frac{1}{|\mathcal{D}|}\sum_{n=1}^{|\mathcal{D}|}\left[\frac{\left(y_n-\mu(G_n)\right)^2}{2\sigma^2_\mathrm{ale}(G_n)} + \frac{1}{2}\log\sigma^2_\mathrm{ale}(G_n)\right],
\end{equation}
where $\mathcal{D}$ is the training set. This loss lets the network learn directly from the data how much variance to assign to a given input. Once every ensemble member $m=1,\dots,M$ (or every MC Dropout pass) produces both a mean $\mu_m(G)$ and an aleatoric variance $\sigma^2_{\mathrm{ale},m}(G)$, the total predictive variance decomposes as~\cite{kendallWhatUncertainties2017,lakshminarayananSimpleScalable2017}
\begin{equation}
\label{eq:uq-decomposition}
\sigma^2_\mathrm{total}(G) = \underbrace{\mathrm{Var}_m\left[\mu_m(G)\right]}_{\sigma^2_\mathrm{epi}(G),\ \text{epistemic}} + \underbrace{\mathbb{E}_m\left[\sigma^2_{\mathrm{ale},m}(G)\right]}_{\sigma^2_\mathrm{ale}(G),\ \text{aleatoric}}.
\end{equation}
The first term is the epistemic-only estimate of Eq.~\eqref{eq:mc-moments}. The second term is the aleatoric part that a point-predicting ensemble cannot represent.

Next to the predicted mean, the final output layer returns a variance. A softplus function and a small constant $\varepsilon=10^{-6}$ keep it positive. Both are trained together with the loss of Eq.~\eqref{eq:gaussian-nll}.

We check the uncertainty estimates with a reliability diagram and with a plot of the prediction error against the predicted uncertainty. \ref{app:uq-calibration} describes both tests.

\section{Results and Discussion}
\label{sec:results}

We evaluate the GNN on three prediction tasks: the maximum energy product \bhmax, the coercivity \hc, and the grain-wise nucleation field. A central claim for microstructure-aware graph-based models for mechanical properties is their ability to generalize to larger grain populations and textures~\cite{sim_fip-gnn_2025, hestroffer_graph_2023}. We test this ability for functional properties. For every task, metrics are reported separately on the held-out test set and on the generalization set of graphs with more nodes or a larger domain size than in training. Both sets, together with the training and validation split, follow the fixed data partition of Sec.~\ref{ssec:data-partitioning} (Tab.~\ref{tab:dataset-splits}).

The main advantage of the GNN surrogate is its speed. For microstructures with $200$ to $500$ grains, meshing and the ESW simulation take a median of about $170$\,min on CPUs. Starting from the same tessellation, the GNN builds the graph and predicts in about $1$\,s on a CPU.

\subsection{Maximum energy product prediction}
\begin{figure*}
    \centering
    \includegraphics[width=0.7\linewidth]{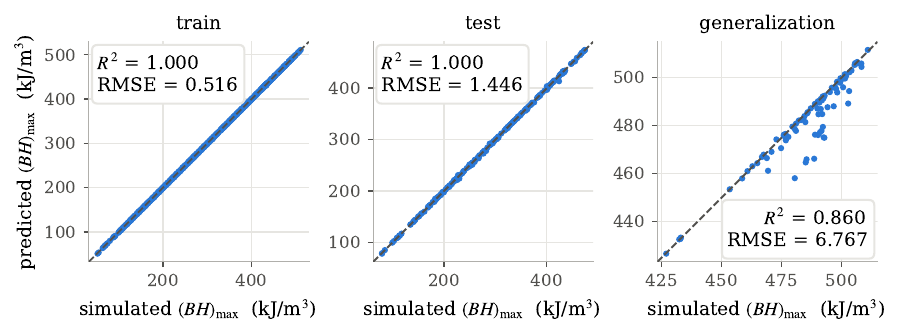}
    \caption{Prediction results for maximum energy product prediction on the train, test, and generalization set. The prediction is the GNN output times $f_\mathrm{mag}^{2}$.}
    \label{fig:bhmax_pred}
\end{figure*}

The energy product $(BH)^{*}_\mathrm{max}$ is predicted with the GNN of Sec.~\ref{sec:gnn-arch}. The \bhmax{} of the magnet is the GNN output times $f_\mathrm{mag}^{2}$. Fig.~\ref{fig:bhmax_pred} shows the prediction of \bhmax{} on the training, test, and generalization sets; a full summary of metrics is given in Tab.~\ref{tab:bhmax_metrics}. The model reaches $R^2>0.99$ on the test set. The saliency analysis below shows that the GNN relies almost entirely on the easy-axis node feature. This agrees with the expression for $(BH)^{*}_\mathrm{max}$ in Eq.~\eqref{eq:bhmax-analytic}, which depends on the grain alignment $\langle\cos\theta\rangle_\Omega$. We discuss it at the end of this section.

\begin{table}
    \centering
    \small
    \caption{Model performance metrics for \bhmax{} prediction. RMSE denotes the
    root-mean-square error and MAE the mean absolute error, both in \unit{kJ/m^3}. The factor $f_\mathrm{mag}^{2}$ is not predicted. It carries most of the spread of \bhmax{}, so RMSE and MAE show the GNN error better than $R^2$.}
    \label{tab:bhmax_metrics}
    \begin{tabular}{lccc}
        \toprule
        Dataset & $R^2$ & RMSE & MAE \\
        \midrule
        Training set & 1.000 & 0.516 & 0.369 \\
        Test set & 1.000 & 1.446 & 0.816 \\
        \addlinespace
        Gen. set & 0.860 & 6.767 & 3.652 \\
        Gen. set ($N > 1500$) & 0.995 & 1.377 & 0.912 \\
        \bottomrule
    \end{tabular}
\end{table}

\begin{figure}
    \centering
    \includegraphics[width=\linewidth]{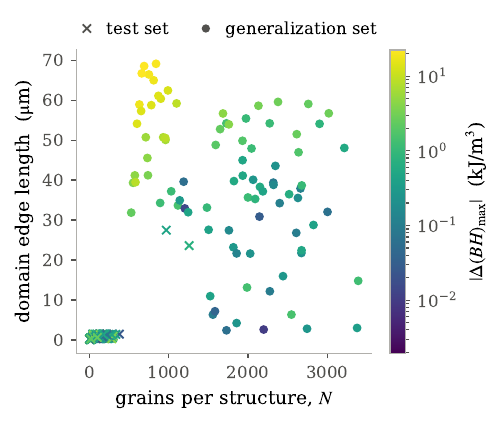}
    \caption{Absolute errors for \bhmax{} prediction on the test set (crosses) and the generalization set (circles) compared to the number of grains and the domain edge length.}
    \label{fig:bhmax_gen}
\end{figure}

The generalization error of the \bhmax{} model depends on the direction of extrapolation. The generalization set leaves the training range in two ways. First, some graphs have more nodes than the training graphs, which have at most $1461$ nodes. Second, some graphs have a larger domain edge length than the training graphs, which reach $29.2$\,\textmu m at most. For a given node count, a larger domain means larger grains. The node features, such as the logarithmic grain volume $\ln\Omega$, then leave the training range. Fig.~\ref{fig:bhmax_gen} shows the absolute error against the number of nodes and the domain edge length, one axis for each direction. The 57 graphs with more than 1500 nodes are predicted well ($R^2 = 0.995$, RMSE $1.38$\,kJ/m$^3$, Tab.~\ref{tab:bhmax_metrics}). On average, \qty{1}{\percent} of their nodes lie outside the training range of $\ln\Omega$. Global mean pooling keeps the pooled vector on the same scale for any number of nodes, so these graphs look to the model like training graphs. The other 31 graphs have 1500 nodes or fewer and belong to the set only because their domain edge length exceeds $30$\,\textmu m. Their RMSE is $11.2$\,kJ/m$^3$. All 18 graphs with an error above $5$\,kJ/m$^3$ are in this second group, with 581 to 1099 nodes and domain edge lengths of $39$ to $69$\,\textmu m. The lower $R^2$ of the full generalization set ($0.86$) therefore comes from very large grains, not from large node counts.

\begin{figure}
    \centering
    \includegraphics[width=\linewidth]{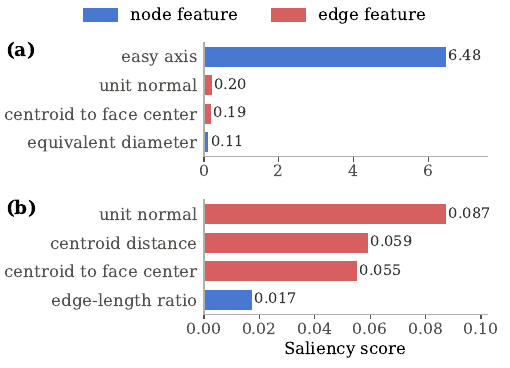}
    \caption{Saliency score for $(BH)^{*}_\mathrm{max}$ prediction on the test set, for the four most important features. (a)~Original easy axis. (b)~Optimized easy axis. Bar length is the mean summed absolute gradient of the model output with respect to the input feature (Sec.~\ref{sec:saliency}).}
    \label{fig:bhmax_saliency_score}
\end{figure}

Fig.~\ref{fig:bhmax_saliency_score}a shows the saliency feature importance, which is described in Sec.~\ref{sec:saliency}, where gradients for the magnetocrystalline easy axis are replaced by projected gradients. The figure shows the four most important features. It can be seen that the most important feature for the prediction of $(BH)^{*}_\mathrm{max}$ is the magnetocrystalline easy axis.


Since the magnetocrystalline easy axis is the most important feature for the prediction of $(BH)^{*}_\mathrm{max}$, we optimize it as described in Sec.~\ref{sec:saliency} (Eq.~\eqref{eq:ea_opt}). On the test set, the optimization yields an almost uniform easy-axis distribution along the $z$-axis. This is the expected optimum and serves as a sanity check for the model. Fig.~\ref{fig:bhmax_saliency_score}b shows the four most important features for the optimized test set. The influence of the other features stays low, but their order changes.


%
    

The dominant role of the easy axis has an explanation. The rank correlation between the mean misalignment angle and $(BH)^{*}_\mathrm{max}$ is almost perfect, $\rho=-1.00$. This can be explained because Eq.~\eqref{eq:bhmax-analytic} provides a formula for this relationship. For a magnet whose demagnetization curve is square, the maximum energy product is limited by the remanence $J_\mathrm{r}$ to $(BH)_\mathrm{max}=J_\mathrm{r}^{2}/4\mu_0$, an upper bound which is reached whenever the coercive field satisfies $\mu_0 H_\mathrm{C}\ge J_\mathrm{r}/2$; below that threshold the energy product becomes coercivity- rather than remanence limited~\cite{coey_magnetism_2009, skomski_permanent_2019, skomski_giant_1993}. The remanence is the polarization component along the $z$ direction (the direction of the applied field) that remains when the external field is removed after saturation along $z$. Without an applied field, each uniformly magnetized grain is polarized along its easy axis, so grain $i$ contributes $J_\mathrm{s}\cos\theta_i$ to the remanence. The remanence of the magnet is the average of these contributions, weighted by the grain volumes $\Omega_i$ and multiplied by $f_\mathrm{mag}$, $J_\mathrm{r}=f_\mathrm{mag}J_\mathrm{s}\langle\cos\theta\rangle_\Omega$ with $\langle\cos\theta\rangle_\Omega=\sum_i \Omega_i\cos\theta_i/\sum_i \Omega_i$ \cite{stoner_mechanism_1948, kronmuller_micromagnetism_2003}. Combining the two gives

\begin{equation}
  \begin{aligned}
  (BH)_\mathrm{max}&=\frac{\bigl(f_\mathrm{mag}\,J_\mathrm{s}\,\langle\cos\theta\rangle_\Omega\bigr)^{2}}{4\mu_0}=f_\mathrm{mag}^{2}\,(BH)^{*}_\mathrm{max},\\
  (BH)^{*}_\mathrm{max}&=\frac{\bigl(J_\mathrm{s}\,\langle\cos\theta\rangle_\Omega\bigr)^{2}}{4\mu_0},
  \end{aligned}
  \label{eq:bhmax-analytic}
\end{equation}

where $J_\mathrm{s}$ and $\mu_0$ are constants. The GNN does not receive this formula. Its node features contain the quantities needed for $(BH)^{*}_\mathrm{max}$: the easy-axis unit vector, whose $z$ component is $\cos\theta_i$, and the log volume $\ln\Omega_i$. To reproduce $(BH)^{*}_\mathrm{max}$, it has to learn the volume-weighted average and the constant prefactor $J_\mathrm{s}^{2}/4\mu_0$ from the data. Since the smallest simulated coercive field is $2.19\,\mathrm{T}$ and $J_\mathrm{r}/2\le0.81\,\mathrm{T}$, all polycrystalline microstructures of the dataset are remanence limited. 

\begin{figure}[ht]
\centering
\includegraphics[width=0.8\linewidth]{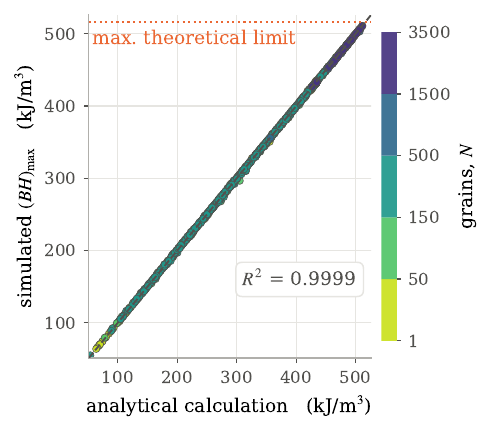}
\caption{Simulated versus analytical maximum energy product \bhmax{} (Eq.~\eqref{eq:bhmax-analytic}) for all 1612 microstructures. The color shows the number of grains $N$. The dashed line marks perfect agreement. The dotted line is the limit for perfectly aligned easy axes and $f_\mathrm{mag}=1$, $J_\mathrm{s}^2/4\mu_0=515.7\,\mathrm{kJ/m^3}$.}
\label{fig:bhmax-loops}
\end{figure}

Fig.~\ref{fig:bhmax-loops} compares Eq.~\eqref{eq:bhmax-analytic} with the simulated energy products. The agreement is very good for all values.

Eq.~\eqref{eq:bhmax-analytic} applies only within the assumptions of this dataset, which consists of uniaxial single-domain grains, fixed $J_\mathrm{s}$, nearly square demagnetization curve, and $\mu_0H_\mathrm{C}\ge J_\mathrm{r}/2$ everywhere.

Although $(BH)^{*}_\mathrm{max}$ can be calculated analytically for this dataset, training a GNN for it is a useful check of whether the model learns a physically meaningful relation.

The Spearman correlation between \hc and \bhmax{} is $-0.38$, see Fig.~\ref{fig:feature-corr}. This reflects the typical trade-off between coercivity and \bhmax{}. Without the non-magnetic phase, the correlation with $(BH)^{*}_\mathrm{max}$ is $+0.71$.

\subsection{Coercivity prediction}
\begin{figure*}
    \centering
    \includegraphics[width=0.7\linewidth]{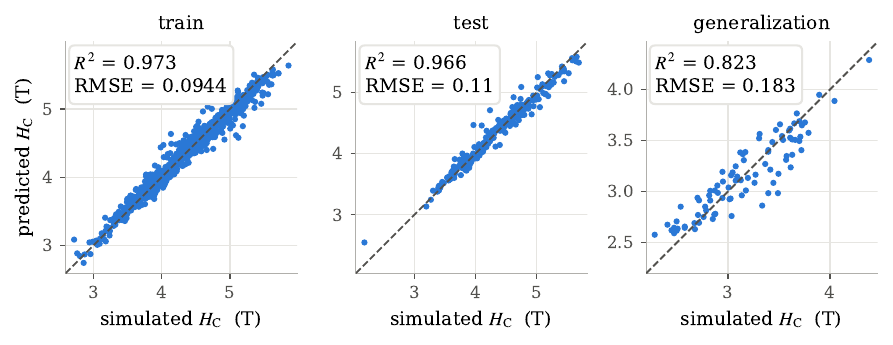}
    \caption{Prediction results for coercivity prediction on the train, test, and generalization set.}
    \label{fig:coercivity_pred}
\end{figure*}

We next predict the coercivity \hc. Fig.~\ref{fig:coercivity_pred} shows the prediction results for training, testing, and generalization sets. Tab.~\ref{tab:hc_metrics} shows a summary of the model performance across the different datasets. The accuracy is lower on the generalization set than on the test set, but the model still reproduces the overall trend. The absolute error within the generalization set does not depend clearly on the number of grains. Compared to the generalization set, the test set covers a substantially smaller range of both the number of grains and the domain edge length. Within the generalization set, the error does, however, tend to increase with the domain edge length.

\begin{table}
    \centering
    \small
    \caption{Model performance metrics for \hc prediction. RMSE denotes the
    root-mean-square error and MAE the mean absolute error, both in \unit{T}.}
    \label{tab:hc_metrics}
    \begin{tabular}{lccc}
        \toprule
        Dataset & $R^2$ & RMSE & MAE \\
        \midrule
        Training set & 0.973 & 0.094 & 0.065 \\
        Test set & 0.966 & 0.110 & 0.078 \\
        \addlinespace
        Gen. set & 0.823 & 0.183 & 0.147 \\
        Gen. set ($N > 1500$) & 0.835 & 0.176 & 0.144 \\
        \bottomrule
    \end{tabular}
\end{table}

\begin{figure}
    \centering
    \includegraphics[width=\linewidth]{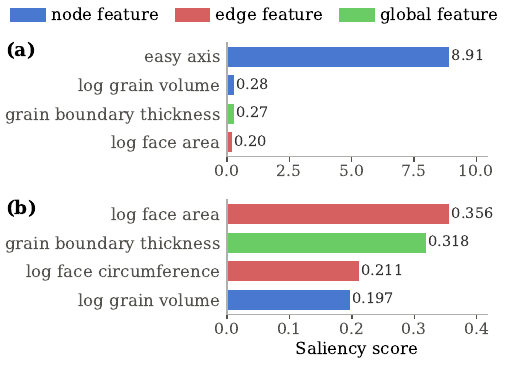}
    \caption{Saliency score for \hc prediction on the test set, for the four most important features. (a)~Original easy axis. (b)~Optimized easy axis. Bar length is the mean summed absolute gradient of the model output with respect to the input feature (Sec.~\ref{sec:saliency}).}
    \label{fig:coercivity_saliency_score}
\end{figure}

Fig.~\ref{fig:coercivity_saliency_score}a shows that also for coercivity the magnetocrystalline easy axis is the most significant feature. If we use the same optimization strategy \eqref{eq:ea_opt}, we see in Fig.~\ref{fig:coercivity_saliency_score}b that other features become more important for the model, mainly the face geometry, the grain boundary thickness and the grain volume. Also, this optimization results in an almost uniform distribution along the $z$-axis.

%

\subsection{Uncertainty of the coercivity prediction}
\label{sec:uq-results}

We apply both methods of Sec.~\ref{ssec:uq-method} to the coercivity model and assess them on the test set and the generalization set (Tab.~\ref{tab:dataset-splits}).

\begin{figure*}[t]
\centering
\includegraphics[width=\textwidth]{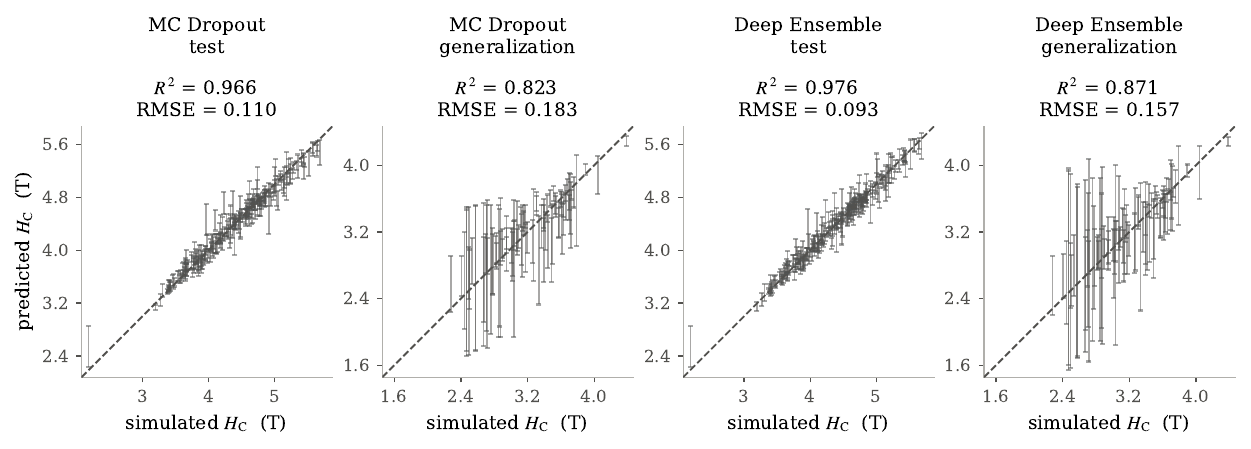}
\caption{Simulated vs.\ predicted coercivity with $\pm1\sigma_\mathrm{total}$ prediction intervals. From left to right: MC Dropout on the test set and on the generalization set, then the Deep Ensemble on the same two sets. Each bar is centered on the predicted value. On the test set both methods produce accurate predictions with error bars that match the residual scatter. On the generalization set the MC-Dropout intervals widen only through the learned aleatoric variance, whereas the ensemble additionally reduces the errors and widens its intervals where members disagree.}
\label{fig:uq-parity}
\end{figure*}

Fig.~\ref{fig:uq-parity} shows predicted against simulated coercivity with $\pm1\sigma_\mathrm{total}$ intervals. For the test set both methods lie on the diagonal and are nearly indistinguishable, $R^2=0.97$ and $0.98$ with $\mathrm{RMSE}=0.11$ and $0.09$\,T, and their error bars match the residual scatter. On the generalization set, however, the two methods report slightly different accuracies. MC Dropout drops to $R^2=0.82$ ($\mathrm{RMSE}=0.18$\,T). On the generalization set, the ensemble achieves $R^2=0.87$ and $\mathrm{RMSE}=0.16$\,T, outperforming each of its five individual members. At the same time, the ensemble yields a larger predictive uncertainty.

On the test set, MC Dropout is well calibrated and the Deep Ensemble is moderately underconfident, see~\ref{app:uq-calibration}. For both methods, the aleatoric variance is much larger than the epistemic variance. For MC Dropout, the mean aleatoric and epistemic uncertainties are $\bar\sigma_\mathrm{ale}=0.095$\,T and $\bar\sigma_\mathrm{epi}=0.011$\,T. The epistemic share of the total variance is $1.2\,\%$ for MC Dropout and $16\,\%$ for the Deep Ensemble. Averaging over the five members lowers the RMSE from a single-member average of $0.11$ to $0.09$\,T. The members perform nearly identically, with $R^2$ between $0.96$ and $0.97$.

\begin{figure*}
\centering
\includegraphics[width=0.7\linewidth]{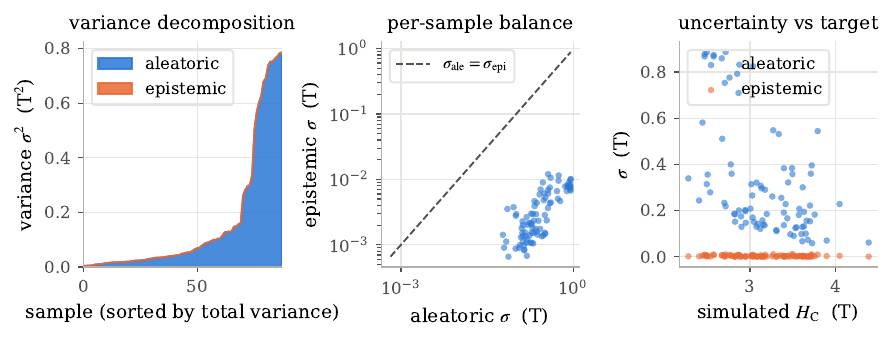}\\
\includegraphics[width=0.7\linewidth]{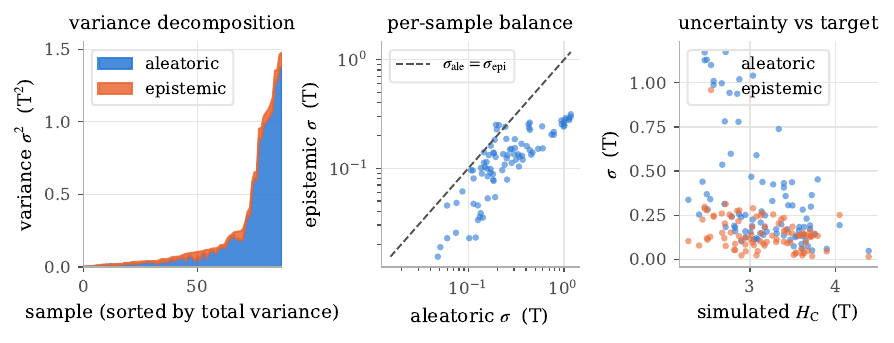}
\caption{Decomposition of the predictive variance (Eq.~\eqref{eq:uq-decomposition}) on the generalization set for MC Dropout (top) and the Deep Ensemble (bottom). Here, each sample is one graph. Left: per-sample stacked aleatoric (blue) and epistemic (orange) variance, sorted by total. Center: per-sample balance of the two components. Right: both components vs.\ the simulated coercivity. MC-Dropout epistemic uncertainty is negligible despite the distribution shift, and the total is carried by the aleatoric head. Ensemble disagreement contributes a substantial, input-dependent part. Its absolute size is largest for the samples with the largest total uncertainty, although its share of the total is small there.}
\label{fig:uq-decomposition-ext}
\end{figure*}

On the generalization set, the point-prediction error of MC Dropout grows. Its predicted total uncertainty also increases, leaving the model slightly underconfident, see~\ref{app:uq-calibration}. Its epistemic component nevertheless decreases from $\bar\sigma_\mathrm{epi}=0.011$\,T to $0.004$\,T, or from $1.2\,\%$ to $0.02\,\%$ of the total variance. It falls while the true error grows. This agrees with earlier reports that the uncertainty of MC Dropout is unreliable for data that differ from the training data~\cite{lakshminarayananSimpleScalable2017}. The decrease is expected from graph size. Dropout is drawn independently for each grain, so its effect on the mean pooling shrinks roughly as $1/\sqrt{N}$. Already within the test set, the epistemic uncertainty falls as $N$ grows. The Deep Ensemble provides the epistemic response that MC Dropout lacks (Fig.~\ref{fig:uq-decomposition-ext}). Its member disagreement grows by a factor of $3.5$ ($\bar\sigma_\mathrm{epi}=0.04 \rightarrow 0.14$\,T), reaching $20\,\%$ of the total variance, and the input dependence of the disagreement is visible at the level of individual members: their generalization-set $R^2$ scatters between $0.66$ and $0.84$. The ensemble's intervals are too wide. All calibration metrics are in~\ref{app:uq-calibration}.

Only the epistemic term of the Deep Ensemble grows on the generalization set. For active learning, ensemble disagreement is therefore the appropriate uncertainty estimate to select which microstructures to simulate next.


\subsection{Nucleation field prediction}

The third task is to predict the nucleation field of the grains. To measure the order of switching, we compute the Spearman correlation coefficient. Tab.~\ref{tab:hsw_metrics} shows the prediction performance across the different datasets for this task. The Spearman values are computed by pooling the nodes of all graphs; computing it per graph and averaging gives lower values (0.701/0.708/0.212 for training/test/generalization), since the pooled metric is largely driven by differences between graphs in the mean nucleation field.

\begin{table}
    \centering
    \small
    \caption{Model performance metrics for nucleation field prediction. RMSE denotes the root-mean-square error and MAE the mean absolute error, both in \unit{T}.}
    \label{tab:hsw_metrics}
    \begin{tabular}{lcccc}
        \toprule
        Dataset & $R^2$ & RMSE & MAE & Spearman Corr. \\
        \midrule
        Training set & 0.902 & 0.230 & 0.167 & 0.950 \\
        Validation set & 0.885 & 0.222 & 0.161 & 0.941 \\
        Test set & 0.913 & 0.246 & 0.178 & 0.956 \\
        \addlinespace
        Gen. set & 0.360 & 0.455 & 0.344 & 0.633 \\
        \bottomrule
    \end{tabular}
\end{table}

\begin{figure*}
    \centering
    \includegraphics[width=0.7\linewidth]{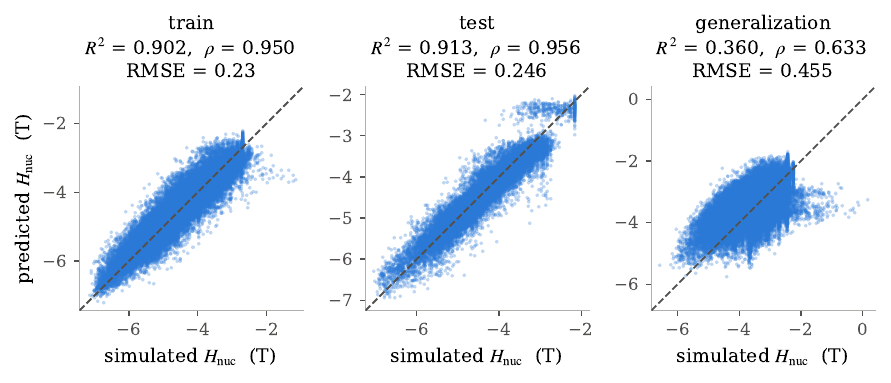}
    \caption{Predicted vs.\ simulated nucleation field $H_{\mathrm{nuc},j}$ for the training, test, and generalization sets. Each point is one grain. Dashed line: perfect agreement. $\rho$ is the Spearman rank correlation. The axes show the field with its sign, which is negative at reversal.}
    \label{fig:switching_parity}
\end{figure*}

Fig.~\ref{fig:switching_parity} shows the parity plot for all three sets. The model is accurate on the test set, but the accuracy drops substantially on the generalization set.

Since we do not have a scalar output for this model, computing saliency scores directly would be rather costly, since it would require a backpropagation step for each grain. Instead, we can accumulate the nucleation field prediction by taking the mean and compute the gradient regarding the accumulated output. While this does not give us the exact gradients, we can expect that the influence of far-away grains is weak, hence giving us a rough estimate of the actual score. On the test set, as for coercivity, the easy axis is by far the most important feature. The next features differ: for the nucleation field they are the face normal, area and circumference, and for coercivity the grain volume and grain boundary thickness.


\subsection{Grain-size dependence: comparison with simulation and experiment}
\label{ssec:comparison-experiment}

To test how well the GNN transfers to different types of microstructures, we predict the coercive field \hc for a comparison set of microstructures with an average grain size of 0.10, 0.5, 1.8, and 7.3\,\textmu m, which were simulated with the ESW and already investigated in~\cite{kovacs2023physics}. Each structure contains two grain-size distributions: the primary distribution defines the magnetic grains, while the secondary distribution, containing smaller and fewer grains, is used to represent non-magnetic inclusions. The inclusions have no nodes or edges in the graph. Ten microstructure realizations are available for each grain size, giving 40 structures in total. A fifth size (29.3\,\textmu m) was excluded as out-of-distribution and is not considered further.

\begin{figure}[htbp]
  \centering
  \includegraphics[width=0.8\linewidth]{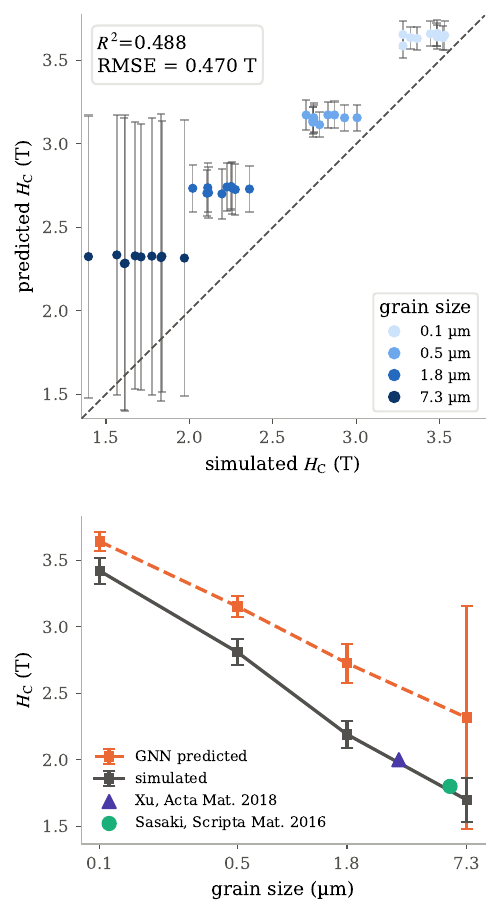}
  \caption{%
    Comparison of Deep Ensemble predictions with ESW-simulated coercive fields for
    the comparison set with average grain sizes 0.10--7.3\,\textmu m.
    \textbf{Top:} parity plot for individual structures; error bars show
    Deep Ensemble uncertainty.
    \textbf{Bottom:} mean coercive field as a function of grain size (log scale). Error bars show the mean Deep Ensemble uncertainty (GNN) and the standard deviation over the ten realizations (simulation). The triangle~\cite{xu_microstructure_2018} and the circle~\cite{sasaki_formation_2016} show experimental values from sintered NdFeB magnets.%
  }
  \label{fig:comparison_experiment}
\end{figure}

Fig.~\ref{fig:comparison_experiment} shows the Deep Ensemble predictions against the ESW-simulated \hc values (top panel) and the grain-size dependence of both (bottom panel). The GNN overpredicts \hc across all grain sizes, with the offset growing monotonically from $0.22$\,T at $0.10$\,\textmu m to $0.62$\,T at $7.3$\,\textmu m. We attribute this offset mainly to the broader grain-size distribution and the larger easy-axis misalignment of the comparison set compared with the training data. The former dominates for small grains, whereas the latter becomes important for larger grains, where the structures also lie increasingly outside the training distribution. Additional simulations in which the non-magnetic inclusions were replaced by magnetic grains showed that the inclusions increase \hc by only about 30\,mT. Therefore, the non-magnetic inclusions do not explain the offset. The predicted uncertainty of the Deep Ensemble grows monotonically with grain size, as the structures move further outside the training data. Values are 0.074, 0.082, 0.146, and 0.837\,T. The disagreement between the five members stays below the offset at every size.

The bottom panel also includes two experimental coercivity values from sintered NdFeB magnets reported in the literature: 2.0\,T at a grain size of 3.3\,\textmu m~\cite{xu_microstructure_2018} and 1.8\,T at 6\ \textmu m~\cite{sasaki_formation_2016}. Both experimental points lie close to the ESW grain-size trend, which gives about 2.0 and 1.8\,T at these sizes. The ESW therefore reproduces the measured coercivity of sintered magnets, while the GNN predictions at these sizes are about 0.6\,T higher for the reasons discussed above.

\section{Conclusions and Outlook}
\label{sec:conclusions}

After the tessellation, the GNN surrogate is about $10^4$ times faster than meshing and the ESW simulation.

This work set out to answer two questions beyond predictive accuracy: (1) what features a GNN surrogate for micromagnetic simulation actually uses for prediction, (2) and when its predictions should be trusted.

On the first question, gradient-based saliency attributes all three targets, maximum energy product, coercivity, and per-grain nucleation field, primarily to the easy-axis orientation. For $(BH)^{*}_\mathrm{max}$, this is consistent with the analytical expression, which depends only on the volume-weighted texture. By fitting the data, the network indirectly reproduces this relation.

When the dominant easy-axis influence is removed by optimization, coercivity becomes sensitive to grain geometry and boundary descriptors. This is consistent with nucleation being governed by local demagnetizing fields at grain surfaces. These results suggest that surrogate-based screening of microstructures could identify favorable grain-size distributions, boundary-thickness ranges, or texture degrees that improve coercivity. A thicker intergranular phase, however, lowers the maximum energy product. Connecting such computational design rules to experimental microstructure characterization is still open.

On the second question, MC Dropout and deep ensembles, both with a heteroscedastic variance head, differ on the generalization set. On the test set both estimators give good results. On graphs larger than those of the training set, the mean ensemble disagreement grows by a factor of $3.5$, whereas the epistemic estimate of MC Dropout shrinks. In our setup, ensemble disagreement is therefore the better uncertainty estimate for active-learning workflows that select the most informative microstructures for simulation.

The GNN was also evaluated on grain structures with grain diameters 0.10--7.3\,\textmu m, outside the dataset described in Sec.~\ref{ssec:param-ranges}. The GNN reproduces the decrease in coercivity with increasing grain size found in the ESW simulations. However, it overestimates \hc by 0.22--0.62\,T, increasingly for larger grains. We attribute this mainly to the fact that the grain-size distribution and easy-axis misalignment of these structures are not well covered by the training data. The ESW simulations themselves agree with experimental coercivity values of sintered NdFeB magnets.

Several extensions are worth exploring. (1) Coupling the GNN encoder with a recurrent model such as a Long Short-Term Memory (LSTM) network to predict the full demagnetization curve would give the surrogate access to the complete hysteresis response. (2) Rather than predicting coercivity directly, a GNN could learn the microstructural factor $N_\mathrm{eff}$ in the Kronm\"uller equation $H_\mathrm{C} = \alpha H_\mathrm{N} - N_\mathrm{eff} M_\mathrm{s}$, separating the intrinsic material contribution from the geometry-dependent demagnetizing correction and potentially allowing transferability across material systems. In this equation, $\alpha$ accounts for the reduction of the nucleation field by defects and misalignment, and $N_\mathrm{eff}$ is the effective local demagnetizing factor. (3) The generalization gap may be driven in part by the finite simulation domain. Surface grains experience a different demagnetizing environment than bulk grains. Training on microstructures simulated with periodic boundary conditions would remove this surface effect and could extend the range over which the model generalizes. (4) Since the surrogate predicts from a graph in milliseconds and is differentiable, it can serve as the forward model for inverse design, searching grain-size, boundary-thickness and texture parameters for target \hc and \bhmax{}, whether by gradient-based optimization or by gradient-free evolutionary search. Restricting the search to regions of low ensemble disagreement would keep the optimizer from exploiting extrapolation errors. Transfer learning could extend GNNs to more complex microstructural simulations and to magnets of different composition (e.g., rare-earth-free magnets). It has recently been shown to be beneficial for GNNs in the mechanical realm~\cite{tran_multi-fidelity_2026}. To support this, we provide the full dataset via Zenodo.


\section*{Acknowledgements}
This research was funded in whole or in part by the Austrian Science Fund (FWF) [\href{https://doi.org/10.55776/P35413}{10.55776/P35413}, \href{https://doi.org/10.55776/PAT7615923}{10.55776/PAT7615923}]. For the purpose of Open Access, the authors have applied a CC BY public copyright license to any Author Accepted Manuscript (AAM) version arising from this submission. The computations were partly achieved by using the Austrian Scientific Cluster (ASC) via the funded projects No. 71140, 71952 and 72862. C.O.W.T. is a recipient of an APART-MINT Fellowship of the Austrian Academy of Sciences at the Erich Schmid Institute of Materials Science of the Austrian Academy of Sciences.

\section*{Declaration of generative AI and AI-assisted technologies in the manuscript preparation process}
During the preparation of this work, the authors used several AI-assisted tools. Grammarly (v1.2.265.1895) and the Microsoft Word spelling and grammar checker were used to improve the language and readability of the manuscript. ChatGPT~4o (OpenAI) and Claude (Anthropic) were used as coding assistants during the development of data-processing pipelines, neural-network training routines, and analysis scripts. Claude was additionally used to assist in drafting portions of the manuscript text and in the creation of explanatory figures. After using these tools, the authors reviewed and edited all content as needed and take full responsibility for the content of the published article.


\section*{CRediT authorship contribution statement}
\textbf{H. Moustafa:} Writing – review \& editing, Writing – original draft, Conceptualization, Visualization, Validation, Investigation, Software, Resources, Methodology, Formal analysis, Data curation.\\
\noindent\textbf{S. Schaffer:} Writing – review \& editing, Writing – original draft, Conceptualization, Visualization, Validation, Investigation, Software, Resources, Methodology, Formal analysis, Data curation.\\
\noindent\textbf{C.O.W. Trost:} Writing – review \& editing, Writing – original draft, Conceptualization, Visualization, Validation, Investigation, Software, Resources, Methodology, Formal analysis, Data curation, Project administration, Funding acquisition.\\
\noindent\textbf{A. Kovacs:} Writing – review \& editing, Writing – original draft, Investigation, Formal analysis, Methodology, Validation, Resources, Supervision.\\
\noindent\textbf{L. Exl:} Writing – review \& editing, Writing – original draft, Investigation, Formal analysis, Methodology, Validation, Resources, Supervision, Project administration, Funding acquisition.\\
\noindent\textbf{H. Oezelt:} Writing – review \& editing, Writing – original draft, Investigation, Formal analysis, Methodology, Validation, Resources, Supervision, Project administration, Funding acquisition.

\section*{Declaration of competing interest}
The authors declare that they have no known competing financial interests or personal relationships that could have appeared to influence the work reported in this paper.

\section*{Data availability}
The dataset of 1612 simulated microstructures (370\,021 grains) with their coercive fields, maximum energy products $(BH)^{*}_\mathrm{max}$ and per-grain nucleation fields, the raw simulation output of the ESW, and the figures of this paper are available on Zenodo under a CC~BY~4.0 license: \href{https://doi.org/10.5281/zenodo.25201686}{10.5281/zenodo.25201686}.
The code (Python package, training pipelines, trained model checkpoints, and the scripts that regenerate the figures and reported metrics from the dataset) is released under the MIT license at \url{https://github.com/heisammoustafa/micromagnetic-gnn} and archived on Zenodo: \href{https://doi.org/10.5281/zenodo.24367671}{10.5281/zenodo.24367671} (all versions; this paper uses v1.0.2, \href{https://doi.org/10.5281/zenodo.25201940}{10.5281/zenodo.25201940}).
The microstructures of the comparison set in Sec.~\ref{ssec:comparison-experiment} were taken from~\cite{kovacs2023physics} and are not part of the record.

\appendix

\section{Feature correlations and redundancy}
\label{ssec:feature-correlations}

The node and edge descriptors of Sec.~\ref{ssec:graph-representation} are strongly redundant: within a microstructure the four size descriptors carry only two independent degrees of freedom. Since these relations follow from geometry and physics, we speak of grains and microstructures here.
\subsection{Sources of redundancy}

Two descriptors follow directly from other quantities. The equivalent diameter, $d_\mathrm{eq}=(6\Omega/\pi)^{1/3}$, is the diameter of a sphere with the same volume as the grain. The sphericity is $\Psi=\pi d_\mathrm{eq}^{2}/S$, where $S$ is the total surface area of the grain. Both can be computed from $\Omega$ and $S$. Within a microstructure, the four descriptors $\{\Omega,S,\Psi,d_\mathrm{eq}\}$ therefore contain only two independent quantities. We can choose these to be $d_\mathrm{eq}$ and $\Psi$. The first describes the size of the grain. The second is dimensionless and describes how much the shape differs from a sphere. It  equals 1 for a sphere. In our data it ranges from $0.31$ to $0.95$, with a median of $0.79$. A single number cannot fully describe a shape, however. The remaining descriptors therefore still add some independent shape information.

The other size descriptors are not given by an exact formula, but they still scale with the grain size. $L$ grows in proportion to $d_\mathrm{eq}$. For a shared boundary face, the area grows as $d_\mathrm{eq}^{2}$ and the circumference as $d_\mathrm{eq}$. If all grains had the same shape, $L$ would be a fixed multiple of $d_\mathrm{eq}$. It would then add no new information. Within one tessellation, this is nearly the case. The ratio $L/d_\mathrm{eq}$ varies by only $10\,\%$ from grain to grain. This variation is the shape information that $L$ adds to the size. Between microstructures, the ratio itself changes, because Neper~\cite{queyNeper2011} produces different grain shapes for different settings. The ratio depends almost entirely on the aspect ratio. Its median rises steadily from $12.3$ for $\mathrm{AR}\in[1.0,1.5)$ to $19.1$ for $\mathrm{AR}\in[5.0,6.0]$.

\subsection{Choice of correlation measure}

We measure this collinearity with the Spearman rank correlation $\rho$ instead of Pearson's $r$. Pearson's $r$ measures linear relations, but the size descriptors are related by power laws. For example, a fit over all $370\,021$ grains gives $\Omega\propto L^{2.97}$, which is within $1\,\%$ of the geometric exponent of 3. The grain volumes are also very uneven: a few grains are much larger than the rest. As a result, Pearson's correlation between $\Omega$ and $L$ is only $r=0.74$. The Spearman correlation is $\rho=0.98$ and correctly shows that the dependence is nearly deterministic. The rank correlation also suits a neural network. Such a network can learn to transform an input~\cite{hornik1998multilayer}, for example to take the cube root of $\Omega$. Two descriptors that always rise and fall together therefore carry the same information, even if a straight line fits them poorly. Neither coefficient detects non-monotone dependence.

\subsection{Correlations at node, edge and graph level}

\begin{figure*}[p]
\centering
\includegraphics[width=0.59\textwidth]{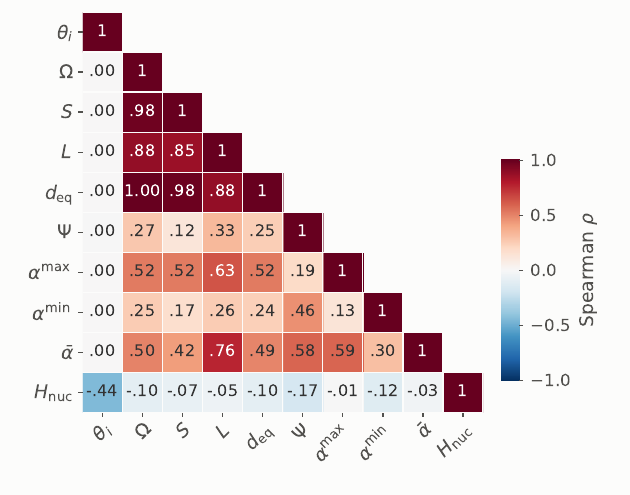}
\hfill
\includegraphics[width=0.4\textwidth]{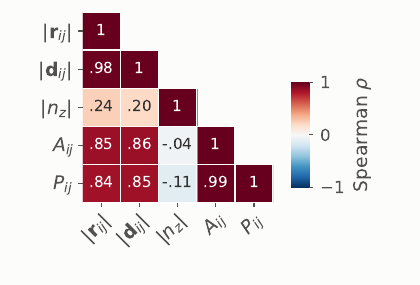}\\[1ex]
\includegraphics[width=0.8\textwidth]{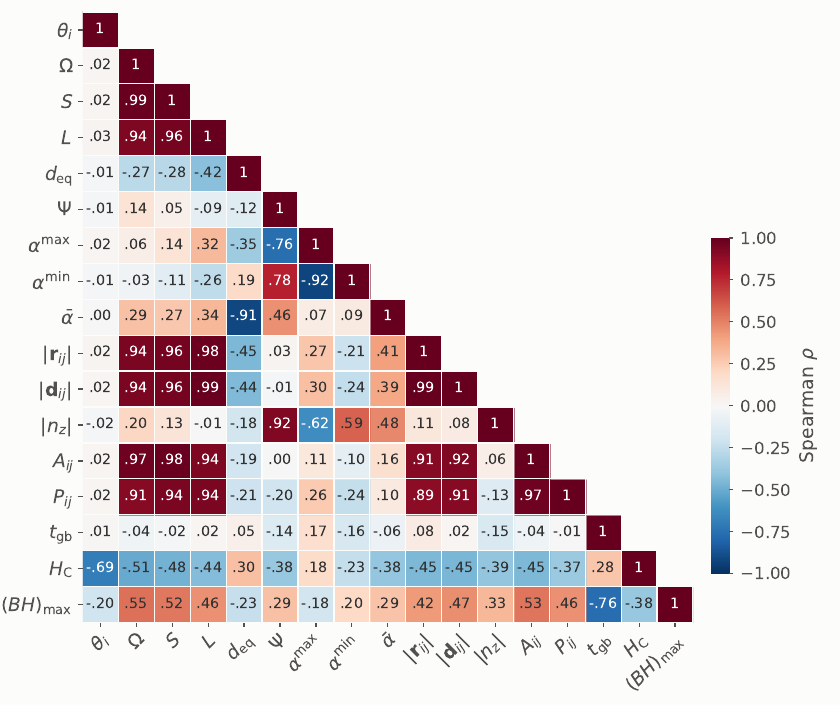}
\caption{Spearman rank correlations of the feature sets, labelled with the symbols of Tab.~\ref{tab:features} ($S$: grain surface area; $\theta_i$: angle between the magnetocrystalline easy axis and the field direction; $H_\mathrm{nuc}$: per-grain nucleation field). Top left: node descriptors together with the per-grain nucleation field, computed within each microstructure and averaged over the 1188 microstructures with at least 50 grains. Top right: edge descriptors, pooled over all shared boundary faces; vector-valued features are reduced to their magnitude, the face normal to $|n_z|$. Bottom: graph level, where all node and edge descriptors enter as per-microstructure means, together with $t_\mathrm{gb}$, \hc and \bhmax{}. Only the lower triangle is shown, the matrices being symmetric.}
\label{fig:feature-corr}
\end{figure*}

Fig.~\ref{fig:feature-corr} shows the rank-correlation matrices, and Tab.~\ref{tab:feature-corr} lists the strongest pairs. The node-level matrix is computed within each microstructure, because the node-level model has to rank the grains inside one microstructure. Here, the size descriptors are all strongly correlated with each other. $d_\mathrm{eq}$ ranks the grains in the same way as $\Omega$, as the formula above requires. The misalignment angle is not correlated with any geometric descriptor, because the easy axes are assigned independently of the tessellation. The dihedral angles are moderately correlated with grain size. At the edge level, the face area and circumference are strongly correlated, but the face normal $|n_z|$ is nearly independent of both. At the graph level, the maximum energy product depends mainly on the boundary thickness and on the mean grain volume. The energy product $(BH)^{*}_\mathrm{max}$ depends mainly on the mean misalignment angle. This angle also has the strongest correlation with the coercive field, ahead of the mean grain volume.

\begin{table}[t]
    \centering
    \small
    \caption{Strongest rank correlations at each level, from the matrices of
    Fig.~\ref{fig:feature-corr}. Node-level values are computed within microstructures and
    averaged; edge-level values are pooled over all shared boundary faces; graph-level values
    use per-microstructure means. The row for $(BH)^{*}_\mathrm{max}$ is computed in the same way as the graph-level matrix.}
    \label{tab:feature-corr}
    \begin{tabular}{llc}
        \toprule
        Level & Pair & $\rho$ \\
        \midrule
        \multirow{6}{*}{Node} 
              & $\Omega$--$S$ & $0.98$ \\
              & $\Omega$--$L$ & $0.88$ \\
              & $S$--$L$ & $0.85$ \\
              & $d_\mathrm{eq}$--$\Omega$ & $1.00$ \\
              & average dihedral angle--$L$ & $0.76$ \\
              & $\theta_i$--any geometric descriptor & $<0.01$ \\
        \midrule
        \multirow{2}{*}{Edge} 
              & face area--face circumference & $0.99$ \\
              & $|n_z|$--face area, circumference & $-0.04$, $-0.11$ \\
        \midrule
        \multirow{6}{*}{Graph}
              & $\theta_i$--$(BH)^{*}_\mathrm{max}$ & $-1.00$ \\
              & $\theta_i$--\hc & $-0.69$ \\
              & $\Omega$--\hc & $-0.51$ \\
              & $t_\mathrm{gb}$--\hc & $0.28$ \\
              & $t_\mathrm{gb}$--\bhmax & $-0.76$ \\
              & $\Omega$--\bhmax & $0.55$ \\
        \bottomrule
    \end{tabular}
\end{table}

Within a single microstructure, the nucleation field of a grain depends mainly on its misalignment angle $\theta_i$. The Spearman correlation is $\rho=-0.44\pm0.30$, averaged over the $1188$ microstructures with at least $50$ grains. Poorly aligned grains therefore reverse first, following the Stoner--Wohlfarth angular dependence~\cite{schrefl1993nucleation}. This dependence is not monotone: it has a minimum near $45^\circ$. Interactions between grains reduce the depth of this minimum to about a third of the value for an isolated grain. To locate the minimum, we divide the nucleation fields of each microstructure by their median and group them by $\theta_i$. The minimum lies in the $40$--$45^\circ$ bin. Because of the texture, however, $88\,\%$ of the grains have $\theta_i$ below $20^\circ$. In this range, the field only decreases with increasing angle, so we do not miss any substantial non-monotone dependence. For these grains, the Pearson correlation ($r=-0.41$) is also close to the Spearman correlation ($\rho=-0.39$), both averaged over the microstructures.

Grain size tells us almost nothing at this level ($\rho=-0.10\pm0.14$ for $\Omega$). The correlation is much stronger when the grains of all microstructures are pooled ($\rho=-0.67$). This reflects differences between microstructures: the nucleation field is lower in microstructures with larger grains~\cite{banceGrainsizeDependent2014}. It is the known logarithmic decrease of coercivity with grain size in Nd-Fe-B~\cite{ramesh1988reversal}, which micromagnetic calculations reproduce for grains separated by non-magnetic phases~\cite{schrefl1993nucleation}.

One caveat concerns $d_\mathrm{eq}$, which is recorded in domain-normalized tessellation units while $\Omega$ is absolute. Within a microstructure the two are therefore strictly monotone, as the figure shows, but pooled over the dataset their rank correlation is negative: $d_\mathrm{eq}$ additionally encodes the size of a grain relative to its own microstructure, which is information the absolute descriptors do not carry.

\subsection{Consequences for the feature set}

Redundancy of this kind does not impair a neural network in the way it impairs a linear model, where collinearity renders coefficients unidentifiable; a GNN with weight decay and feature normalization merely distributes the response across the correlated inputs. What matters is that $\Omega$, $S$ and $L$ are absolute quantities, so their distributions shift systematically on the generalization set, which is defined by larger microstructures. Dimensionless combinations, $\Psi$, $d_\mathrm{eq}$, and ratios such as $L/\Omega^{1/3}$, are invariant under a uniform rescaling of the microstructure and transfer unchanged to larger systems. The other inputs, $\ln\Omega$, the face area and circumference, the edge vectors and $t_\mathrm{gb}$, are absolute. For very large grains, $\ln\Omega$ leaves the training range (Sec.~\ref{sec:results}).

\section{Calibration of the uncertainty estimates}
\label{app:uq-calibration}

We check the uncertainty estimates with two tests. First, we use a \emph{reliability diagram}. We treat each prediction as a Gaussian curve with the predicted mean and width. Its central part that holds $68\%$ of the area is the interval $\pm1\sigma$. For a good model, the simulated value lies inside this interval for about $68\%$ of the unseen test graphs. We repeat this for other shares, such as $10\%$ or $90\%$. The chosen share is the \emph{expected coverage}. The share that actually falls inside is the \emph{observed coverage}. A well-calibrated model puts all points on the diagonal. The Expected Calibration Error, or ECE~\cite{kuleshov_accurate_2018}, is the mean absolute distance of the points from the diagonal. A point at $(0.1, 0.2)$ means that an interval meant to hold $10\%$ holds $20\%$. The error bars are too wide, i.e., the model is underconfident. Points below the diagonal mean the opposite.

Second, we test whether larger error bars go with larger prediction errors~\cite{levi_evaluating_2019,pernot_long_2022}. We sort the test graphs by their predicted uncertainty into bins with the same number of graphs. For each bin, we plot the \emph{observed RMS residual} against the \emph{mean predicted uncertainty}. The RMS residual is the root of the mean squared prediction error in the bin. For a well-calibrated model, the points lie on the diagonal. Then the predicted uncertainty tracks the true spread of errors, for both small and large uncertainties. We summarize this in one number, the \emph{standardized-residual scale}~$s$~\cite{pernot_long_2022}. It is the typical ratio of the prediction error to the predicted uncertainty. A value $s = 1$ means the error bars are right. A value $s > 1$ means they are too narrow, i.e., the model is overconfident. A value $s < 1$ means they are too wide, i.e., the model is underconfident. Multiplying the predicted uncertainties by $s$ rescales them to the true error spread.

\begin{figure*}
\centering
\includegraphics[width=\textwidth]{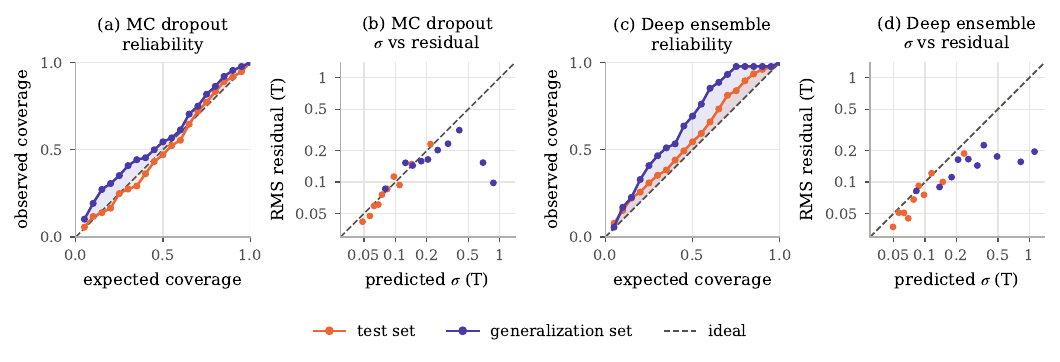}
\caption{Calibration of the total predictive uncertainty $\sigma_\mathrm{total}$ on the test set (orange) and the generalization set (violet) for MC Dropout (a, b) and the five-member Deep Ensemble (c, d). (a, c)~Reliability diagrams: observed vs.\ nominal coverage of central prediction intervals. (b, d)~Mean predicted $\sigma_\mathrm{total}$ vs.\ observed RMS residual in equal-count bins of $\sigma_\mathrm{total}$ (logarithmic axes). MC Dropout is well calibrated for the test set ($s=0.99$) but underconfident on the generalization set ($s=0.86$), where the aleatoric head overestimates the residual spread (cf.\ Fig.~\ref{fig:uq-decomposition-ext}). The Deep Ensemble is conservative on both sets ($s=0.85$ and $0.63$), with above-nominal coverage. Table~\ref{tab:uq-calibration} lists all metrics.}
\label{fig:uq-calibration}
\end{figure*}

Fig.~\ref{fig:uq-calibration} and Tab.~\ref{tab:uq-calibration} show the results for the coercivity model. On the test set, MC Dropout is well calibrated, with $s=0.99$. The Deep Ensemble is moderately underconfident, with $s=0.85$. On the generalization set, MC Dropout is slightly underconfident, with $s=0.86$. The Deep Ensemble intervals are too wide, with $s=0.63$ and a $1\sigma$ coverage of $0.91$ against the expected $0.683$.

\begin{table}[t]
\centering
\small
\caption{Calibration of the total predictive uncertainty $\sigma^2_\mathrm{total}$ (Eq.~\eqref{eq:uq-decomposition}) on the held-out test and generalization sets, for MC Dropout ($M=30$ passes) and the Deep Ensemble ($M=5$ members), both with the heteroscedastic NLL variance head. Ideal values: $\mathrm{Coverage}_{1\sigma}=0.683$, $s=1$, $\mathrm{ECE}=0$ ($s>1$: overconfident, $s<1$: underconfident). $f_\mathrm{epi}$ denotes the mean fraction of the total predictive variance attributed to the epistemic term.}
\label{tab:uq-calibration}
\begin{tabular}{l *{4}{S[table-format=1.4]}}
\toprule
& \multicolumn{2}{c}{MC Dropout} & \multicolumn{2}{c}{Deep Ensemble} \\
\cmidrule(lr){2-3}\cmidrule(lr){4-5}
Metric & {test} & {gen.} & {test} & {gen.} \\
\midrule
RMSE (\unit{\tesla})                   & 0.110 & 0.183  & 0.093 & 0.157 \\
ECE                                    & 0.024 & 0.063  & 0.057 & 0.143 \\
$\mathrm{Coverage}_{1\sigma}$          & 0.69  & 0.73   & 0.80  & 0.91  \\
Residual scale $s$                     & 0.99  & 0.86   & 0.85  & 0.63  \\
$f_\mathrm{epi}$                       & 0.012 & 0.0002 & 0.164 & 0.202 \\
\bottomrule
\end{tabular}
\end{table}

\bibliographystyle{elsarticle-num-names}
\bibliography{references}

\end{document}